\documentclass[onecolumn]{IEEEtran}
\usepackage[utf8]{inputenc}
\usepackage{amsmath,amssymb,amsthm,mathtools,booktabs}
\usepackage{color}
\usepackage{comment}

\usepackage{dsfont}

\allowdisplaybreaks
\newcommand{\E}{\mathbb{E}}
\newcommand{\D}{D}
\newcommand{\dd}{\,\mathrm{d}}
\newcommand{\CN}{\mathcal{CN}}

\newcommand{\Hb}{H_{\mathrm{b}}}
\newcommand{\ind}{\mathds{1}}
\newcommand{\DF}{D_{\mathrm{F}}^{(n)}}
\newcommand{\DR}{D_{\mathrm{R}}^{(n)}}

\newtheorem{definition}{Definition}
\newtheorem{lemma}{Lemma}
\newtheorem{theorem}{Theorem}
\newtheorem{Remark}{Remark}
\newtheorem{Proposition}{Proposition}

\theoremstyle{remark}

\begin{document}

	\title{The Covert Capacity of Noncoherent Rayleigh-Fading Channels Under Forward\\ and Reverse Relative Entropy Constraints}
	
	\author{Chao Qi, \emph{Member, IEEE} and Tobias Koch, \emph{Senior Member, IEEE}
    \thanks{Chao Qi is supported by the Young Scientists Fund of the National Natural Science Foundation of China (Grant No. 62601661) and the Key Program of the National Natural Science Foundation of China(Grant No. 62631024).} 
    \thanks{Tobias Koch has received funding from the Spanish Ministerio de Ciencia, Innovaci\'on y Universidades under Grant PID2024-159557OB-C21 (MICIU/\allowbreak AEI/\allowbreak 10.13039/\allowbreak 501100011033 and ERDF/\allowbreak EU), and from the Comunidad de Madrid under Grant IDEA-CM (TEC-2024/\allowbreak COM-89).}  
		\thanks{Chao Qi is with the School of Computer and Software Engineering, Xihua University, 610039, Chengdu, China (email: chaoqi@mail.xhu.edu.cn).}
		\thanks{Tobias Koch is with the Department of Signal Theory and Communications, Universidad Carlos III de Madrid, 28911, Legan\'es, Spain and also with the Gregorio Mara\~n\'on Health Research Institute, 28007, Madrid, Spain (email: tkoch@ing.uc3m.es).}
	}
	\maketitle

\begin{abstract}
	Covert communications concerns the problem of reliably communicating with a legitimate receiver while ensuring a low probability of detection by a warden. The detection probability is typically measured by comparing the warden's observation distributions under transmission and no-transmission. This paper considers the relative entropy between the distribution under transmission and the distribution under no-transmission (\emph{forward relative entropy}) and the relative entropy between the distribution under no-transmission and the distribution under transmission (\emph{reverse relative entropy}) as covertness measures and obtains a closed-form expression of the covert capacity of the memoryless noncoherent Rayleigh-fading channel. More specifically, the paper demonstrates that, for the noncoherent Rayleigh-fading channel, the forward relative entropy is no smaller than reverse relative entropy. It further derives a converse under reverse relative entropy that matches the rate achievable by on-off keying under forward relative entropy. This demonstrates that the two covertness criteria yield the same covert capacity and resolves the conjecture by Tahmasbi, Savard, and Bloch on the optimality of on-off keying inputs.
\end{abstract}


\section{Introduction} \label{sec:introduction}

Motivated by applications in cognitive radio networks and adversarial communication, covert communications requires a transmitter to reliably communicate with a legitimate receiver while ensuring a low probability of detection by a warden. Bash, Goeckel, and Towsley \cite{Bash13} introduced an information-theoretic model of covert communication for the Gaussian channel. A key result in \cite{Bash13} is \emph{the square root law}: the maximum number of information bits that can be reliably transmitted under this requirement scales like the square root of the blocklength. Subsequent work characterized fundamental limits for discrete memoryless and Gaussian channels~\cite{Wang2016,Bloch2016}, investigated first- and second-order asymptotics of covert communication over binary-input discrete memoryless channels~\cite{TahmasbiBloch2019}, and extended it to multiple-access, Rayleigh-fading, and general additive-noise channels~\cite{ArumugamBloch2019,Tahmasbi2020,Bouette2025}. Moreover, situations where the square-root law may not hold were also studied \cite{Lee2015,Bendary2021}.

In the literature, different covertness measures have been considered. For example, \cite{Bash13,Che2013} use the total variation distance between the warden's observation distribution under transmission $Q^n$ and the distribution under no-transmission $Q_0^n$ to measure probability of detection. Often, the total variation is replaced by the relative entropy, since it is, in general, more tractable for theoretical analyses. More specifically, both the \emph{forward relative entropy} $D(Q^n\| Q_0^n)$ \cite{Wang2016,Bloch2016,TahmasbiBloch2019,Tahmasbi2020} and the \emph{reverse relative entropy} $D(Q_0^n\|Q^n)$~\cite{Bash13,Yan2017Finite,Yan2019Delay,Shahzad2019} have been used in the literature.

In this paper, we consider the covert capacity of the memoryless noncoherent Rayleigh-fading channel. This channel was first studied by Tahmasbi, Savard, and Bloch~\cite{Tahmasbi2020} under the forward relative entropy constraint, who showed that the covert capacity is achieved with an amplitude-constrained input distribution that consists of a finite number of mass points including one at zero. However, their expression for the covert capacity contains an optimization over nonzero input symbols, which is difficult to solve in closed form. They further presented capacity bounds and conjectured that their lower bound, which is based on on-off keying (OOK) inputs with two fixed mass points, is tight. Here, we derive a closed-form expression of the covert capacity of the memoryless noncoherent Rayleigh-fading channel, both under the forward and the reverse relative entropy constraint. More specifically, we first show that, for the considered channel model, the forward relative entropy is lower-bounded by the reverse relative entropy. We then derive a converse under reverse relative entropy that matches the rate achievable by on-off keying under forward relative entropy. As a result, we obtain that, for the noncoherent fading channel, the covert capacities under forward relative entropy and reverse relative entropy are the same and can be achieved with on-off keying inputs with two fixed mass points, thereby proving the conjecture by Tahmasbi, Savard, and Bloch. In contrast to \cite{Tahmasbi2020}, our characterization of the covert capacity is in closed form and does not require the optimization over mass points.

The remainder of the paper is organized as follows. Section~\ref{sec:model} introduces the channel model and the reliability and covertness constraints. Section~\ref{sec:main-result} states the main results. Section~\ref{Sec_Comparision_KL} establishes the comparison of the forward relative entropy and reverse relative entropy. Section~\ref{Sec_Main_Proof} proves the covert capacity result, with achievability and converse bound in Sections~\ref{Sec_Achievability} and~\ref{Sec_Converse}, respectively. Some of the proofs are deferred to the appendices.

\subsection*{Notation}
Upper-case letters, such as $X$, denote scalar random variables and their realizations are written in lower case, e.g., $x$. We use the notations $X^n= (X_1,\ldots,X_n)$ and $x^n= (x_1,\ldots,x_n)$ for length-$n$ vectors.
The sets of real and complex numbers are denoted by $\mathbb{R}$ and $\mathbb{C}$, respectively. Similarly, the set of nonnegative real numbers is denoted by $\mathbb{R}_{\geq}$, and the set of positive integers by $\mathbb{Z}_+$.
Expectation and variance are denoted by $\E[\cdot]$ and $\mathrm{Var}(\cdot)$, respectively.  The distribution of a circularly-symmetric complex Gaussian random variable with mean $\mu$ and variance $\sigma^2$ is denoted by $\mathcal{CN}(\mu,\sigma^2)$. Similarly, the distribution of an exponentially distributed random variable with mean $\mu$ is denoted by $\text{Exp}(\mu)$.
Throughout the paper, $\log(\cdot)$ denotes the natural logarithm function, $a_+$ stands for $\max\{a, 0\}$, $\mathds{1}_{\{\cdot \}}$ denotes the indicator function, and $|\cdot|$ denotes the absolute value. The symbol ``$\stackrel{d}{=}$" indicates equivalence in distribution.

We define the relative entropy between two probability measures $P$ and $Q$ as
\begin{equation}
	\D(P\|Q)\triangleq \E_P\!\left[\log\frac{\mathrm{d}P}{\mathrm{d}Q}\right] 
\end{equation}
The total variation distance between probability measures $P$ and $Q$ with densities $p$ and $q$, respectively, is defined as
\begin{equation}
	V_{\mathrm{T}}(P,Q)	\triangleq \frac{1}{2}\|p-q\|_1,
\end{equation}
where $\|\cdot\|_1$ denotes the $\mathcal{L}_1$ norm.

\section{System Model and Covertness Criteria} \label{sec:model}
\subsection{Noncoherent Rayleigh-Fading Channel}

We consider a Rayleigh-fading channel in which a transmitter, Alice, communicates with a legitimate receiver, Bob, while a warden, Willie, attempts to detect the transmission. The channels to Bob and Willie are both memoryless, and their channel input-output relations are given by
\begin{equation}
	Y_i=H_{\mathrm{b},i}X_i+N_{\mathrm{b},i},\qquad
	Z_i=H_{\mathrm{w},i}X_i+N_{\mathrm{w},i},\qquad i=1,\ldots,n.
	\label{eq:channel}
\end{equation}
The fading coefficients $H_{\mathrm{b},i},H_{\mathrm{w},i}$ and the noises $N_{\mathrm{b},i},N_{\mathrm{w},i}$ are mutually independent across terminals and channel uses, and each is distributed as $\CN(0,1)$. They are also independent of the inputs. All terminals are aware of the statistical distributions of the fading coefficients and noises, but have no knowledge of their realizations. 

Let $\mathcal{M}_n=\{1,\ldots,M_n\}$ be the message set to be transmitted by Alice, and let the message $M$ be uniformly distributed on $\mathcal{M}_n$. The transmitter and Bob share a random secret key $S_n$ that takes values in a measurable space $\mathcal{S}_n$ according to an arbitrary probability distribution $P_{S_n}$. The secret key is independent of the message, the fading coefficients, and the noises. Its realization $s$ is known to the Alice and Bob, but is not revealed to Willie, who knows its distribution and the code construction. For each realization $s$, the key selects a codebook $\mathcal{C}_n(s)=\{x^n(m,s):m\in\mathcal{M}_n\}$. The encoder and decoder depend explicitly on the key, as specified below. Thus, for a random key $S_n$, the codebook $\mathcal{C}_n(S_n)$ is random; Alice and Bob have access to the codebook's realization, whereas Willie has only access to the random codebook. 
	
    The energy of symbol $x_i(m,s)$ is denoted by
	\begin{equation}
		a_i(m,s)\triangleq |x_i(m,s)|^2\in[0,\infty),
		\qquad i=1,\ldots,n,\quad m\in\mathcal{M}_n,\quad s\in\mathcal{S}_n.
		\label{eq:peak}
	\end{equation}
    For a generic input $X_i=x_i$, we further denote $a_i\triangleq |x_i|^2$ for brevity. For the memoryless Rayleigh-fading channel, the corresponding conditional output densities are
\begin{IEEEeqnarray}{rClCll}
	p_{Y_i\mid X_i}(y\mid x_i) & = & \frac{1}{\pi(1+a_i)} \exp\!\left(-\frac{|y|^2}{1+a_i}\right) & \triangleq & \mathsf{p}_{a_i}(y), \quad & y \in \mathbb{C} \IEEEeqnarraynumspace \label{Def_fyx}\\
	q_{Z_i\mid X_i}(z\mid x_i) & = & \frac{1}{\pi(1+a_i)} \exp\!\left(-\frac{|z|^2}{1+a_i}\right) & \triangleq & \mathsf{q}_{a_i}(y), \quad & y\in\mathbb{C}. \IEEEeqnarraynumspace \label{Def_fzx}
\end{IEEEeqnarray}
We denote by $\mathsf{P}_{x^n(m,s)}$ the conditional distribution of Bob's channel outputs $Y^n$, conditioned on the transmitted codeword $x^n(m,s)$. Under no transmission, i.e., when $x^n(m,s)=0$, we denote this distribution by $\mathsf{P}_0^{ n}$.

Denote $U_{Y_i}\triangleq |Y_i|^2$ and $U_{Z_i}\triangleq |Z_i|^2$, $i=1,\ldots, n$. The received-energy vectors $U_Y^n= (U_{Y_1},\ldots,U_{Y_n})$ and
$U_Z^n= (U_{Z_1},\ldots,U_{Z_n})$ are sufficient statistics for Bob's decoding and Willie's detection, respectively~\cite{Tahmasbi2020}.
For an input symbol energy $a\geq0$, $P_a$ and $Q_a$ and denote the single-symbol received-energy distributions at Bob and Willie; $p_a$ and $q_a$ denote their densities, which are given by
\begin{equation}
	p_a(u)=q_a(u)=\frac{1}{1+a}e^{-u/(1+a)},\quad u\geq0.	\label{eq:energy-density}
\end{equation}
In particular, under no transmission, the densities are
\begin{equation}
	p_0(u)=q_0(u)=e^{-u},\qquad u\geq0.	\label{eq:energy-density_0}
\end{equation}
Conditioned on $M=m$ and $S_n=s$, the received energies are independent across channel uses, and their conditional densities are given by
\begin{IEEEeqnarray}{rCll}
	p_{a^n(m,s)}(u^n) & = & \prod_{i=1}^n p_{a_i(m,s)}(u_i), \quad & u^n \in \mathbb{R}_{\geq}^n\IEEEeqnarraynumspace\\
	q_{a^n(m,s)}(u^n) & = & \prod_{i=1}^n q_{a_i(m,s)}(u_i), \quad & u^n \in \mathbb{R}_{\geq}^n. \IEEEeqnarraynumspace \label{eq:conditional-product}
\end{IEEEeqnarray}
Correspondingly, we denote the received-energy distributions corresponding to $x^n(m,s)$ by $P_{x^n(m,s)}$ and $Q_{x^n(m,s)}$, respectively. Similarly, $Q^n$ denotes Willie's received-energy distribution induced by the coding scheme under transmission, and $q^n$ denotes its density. Averaging over both the uniformly distributed message and the secret key gives
	\begin{IEEEeqnarray}{rCll}
		Q^n(u^n) &=&\E_{S_n}\!\left[\frac{1}{M_n}\sum_{m=1}^{M_n}Q_{a^n(m,S_n)}\right], \quad & u^n \in \mathbb{R}_{\geq}^n\label{eq:converse-key-mixture}\\
		q^n(u^n)&=&\E_{S_n}\!\left[\frac{1}{M_n}\sum_{m=1}^{M_n}q_{a^n(m,S_n)}(u^n)\right], \quad & u^n \in \mathbb{R}_{\geq}^n.
		\IEEEeqnarraynumspace\label{eq:mixture}
	\end{IEEEeqnarray}
	Under no transmission, i.e, when $a^n(m,s)=0$ for all $m$ and $s$, Willie's received-energy distribution is $Q_0^{ n}$ with density
	\begin{equation}
		q_0^{ n}(u^n)
		=\prod_{i=1}^n q_0(u_i)
		=\exp\!\left(-\sum_{i=1}^n u_i\right),
		\qquad u^n\in\mathbb{R}_{\geq}^n.
\end{equation}

\begin{definition}\label{def:covert-code}
	Let $\delta>0$ and $0\leq\epsilon_n\leq1$. An $(n,M_n,\epsilon_n,\delta)$ code consists of:
	\begin{enumerate}
		\item A shared secret key $S_n$ of arbitrary distribution $P_{S_n}$ taking value in $\mathcal{S}_n$,
		independent of the message and the channel.
		\item A measurable encoder $\mathsf{f}_n:\mathcal{M}_n\times\mathcal{S}_n\to\mathbb{C}^n$ that maps $(M,S_n)$ into a codeword $X^n=\mathsf{f}_n(M,S_n)$, where we denote $x^n(m,s)=\mathsf{f}_n(m,s)$.
		\item A measurable decoder $\mathsf{g}_n:\mathbb{C}^n\times\mathcal{S}_n\to\mathcal{M}_n$ that maps $(Y^n,S_n)$ to an estimate $\widehat{M}=\mathsf{g}_n(Y^n,S_n)$.
	\end{enumerate}
	For each realization of the secret key $s$, the decoding regions, given by
	\begin{equation}
		\mathcal{D}_m(s)\triangleq\{y^n\in \mathbb{C}^n\colon \mathsf{g}_n(y^n,s)=m\},\qquad m\in\mathcal{M}_n,
	\end{equation}
	are pairwise disjoint. Under the \emph{average error probability constraint}, the code satisfies
	\begin{equation}
		P_{\mathrm e}^{(n)} \triangleq \E_{S_n}\!\left[\frac{1}{M_n}\sum_{m=1}^{M_n}\mathsf{P}_{x^n(m,S_n)}\bigl(\mathcal{D}_m^{\mathrm{c}}(S_n)\bigr)\right] \leq\epsilon_n.\label{eq:reliability1}
	\end{equation}
    Under the \emph{per-codebook error probability constraint}, the code satisfies
    \begin{equation}
        P_{\mathrm{e}}^{(n)}(s) \triangleq \frac{1}{M_n}\sum_{m=1}^{M_n}\mathsf{P}_{x^n(m,s)}\bigl(\mathcal{D}_m^{\mathrm{c}}(s)\bigr) \leq \epsilon_n \label{eq:reliability1_pc}
    \end{equation}
	for every $s\in\mathcal{S}_n$. Similarly, under the \emph{forward relative entropy covertness constraint}, the code satisfies
    \begin{equation}
		\DF\triangleq\D(Q^n\|Q_0^{ n})\leq\delta.
		\label{eq:ForwardKL}
	\end{equation}
    and under the \emph{reverse relative entropy covertness constraint} it satisfies
	\begin{equation}
		\DR\triangleq\D(Q_0^{ n}\|Q^n)\leq\delta.
		\label{eq:ReverseKL} 
	\end{equation}
\end{definition}

\begin{definition}
	For every $\delta>0$, a sequence of $(n,M_n,\epsilon_n,\delta)$ codes is called \emph{$\delta$-achievable} if $\epsilon_n\to0$ as $n\to\infty$. A rate $R \geq 0$ is $\delta$-achievable if there exists a $\delta$-achievable sequence of codes such that
	\begin{equation}
		\liminf_{n\to\infty}\frac{\log M_n}{\sqrt{n\delta}}\geq R.
	\end{equation}
	The \emph{covert capacity} is defined as the supremum of all $\delta$-achievable rates $R$, i.e.,
	\begin{equation}
		C_{\nu,\eta}(\delta)
		\triangleq \sup\left\{ R\geq 0:\ R\text{ is }\delta\text{-achievable} \right\}
		\label{eq:covert-capacity}
	\end{equation}
    where the subscript $\nu$ indicates whether the code satisfies an average or a per-codebook error probability constraint (``$\mathrm{a}$" vs. ``$\mathrm{pc}$"), and $\eta$ indicates whether it satisfies a forward or a reverse relative entropy covertness constraint (``$\mathrm{F}$" vs.\ ``$\mathrm{R}$").
\end{definition}

\subsection{Covertness Constraint and Total Variation}
Willie's detection problem is formulated as a binary hypothesis test based on the received-energy vector $U_Z^n$:
\begin{equation}
	\mathcal{H}_0: U_Z^n\sim Q_0^{ n} \quad\text{(no transmission)},\qquad
	\mathcal{H}_1: U_Z^n\sim Q^n \quad\text{(transmission)}.
\end{equation}
For a measurable test $\phi_n:[0,\infty)^n\to\{0,1\}$, the decision $\phi_n=0$ indicates ``no transmission", whereas $\phi_n=1$ indicates ``transmission". The false-alarm and missed-detection probabilities are defined as
\begin{equation}
	\alpha_n(\phi_n)\triangleq Q_0^{ n}\{\phi_n=1\},\qquad
	\beta_n(\phi_n)\triangleq Q^n\{\phi_n=0\},
\end{equation}
respectively. Following the hypothesis testing formulation in~\cite{Bash13}, Willie's detection performance is measured by the sum $\alpha_n(\phi_n)+\beta_n(\phi_n)$. The minimum sum of false-alarm and missed-detection probabilities over all tests at Willie satisfies 
\begin{equation}
	\xi_n^*\triangleq \min_{\phi_n}\bigl[\alpha_n(\phi_n)+\beta_n(\phi_n)\bigr]=1-V_T(Q^n,Q_0^{n}).
	\label{eq:testing-total-variation}
\end{equation}
Thus, limiting the total variation distance ensures that Willie cannot reliably distinguish transmission from no transmission. By Pinsker's inequality,
\begin{IEEEeqnarray}{rCl}
	V_T(Q^n,Q_0^{n}) & \leq & \sqrt{\frac{1}{2}\D(Q^n\|Q_0^{ n})}, \IEEEeqnarraynumspace \label{eq:pinsker-forward}\\
	V_T(Q^n,Q_0^{n}) & \leq & \sqrt{\frac{1}{2}\D(Q_0^{ n}\|Q^n)}. \IEEEeqnarraynumspace \label{eq:pinsker-reverse}
\end{IEEEeqnarray}
Consequently, either the forward relative entropy constraint $\DF\leq \delta$ or the reverse relative entropy constraint $\DR\leq \delta$ imply that
\begin{equation}
	V_T(Q^n,Q_0^{n})
	\leq \sqrt{\frac{\delta}{2}},
	\qquad 	\xi_n^*\geq 1-\sqrt{\frac{\delta}{2}}. \label{eq:kl-detection-guarantee}
\end{equation}
Both KL divergence constraints therefore yield a lower bound on Willie's minimum sum of false-alarm and missed-detection probabilities. Tahmasbi, Savard, and Bloch~\cite{Tahmasbi2020} studied the covert capacity of noncoherent Rayleigh-fading channels under the forward relative entropy constraint. Here, we demonstrate that the forward and the reverse relative entropy constraints both give rise to the same covert capacity.

\section{Main Results} \label{sec:main-result}

Tahmasbi, Savard, and Bloch~\cite{Tahmasbi2020} studied the covert capacity of noncoherent Rayleigh-fading channels under the average error probability and the forward relative entropy covertness constraint. They showed that the covert capacity is achieved with an amplitude-constrained input distribution that consists of a finite number of mass points including one at zero. However, their expression for the covert capacity contains an optimization over nonzero input symbols, which is difficult to solve in closed form. They further presented capacity bounds and conjectured that their lower bound, which is based on OOK inputs with two fixed mass points, is tight. Our main result is a closed-form expression for the covert capacity of this channel. As we shall show, the expression applies to average and per-codebook error probability, as well as to the forward and the reverse relative entropy covertness constraint. It further coincides with the lower bound by Tahmasbi, Savard, and Bloch~\cite{Tahmasbi2020} achieved by OOK inputs, thereby proving their conjecture regarding the tightness of their lower bound.

\begin{theorem}
	\label{Thm_Capacity}
	For every fixed covertness constraint $\delta>0$, irrespective of whether the average or the per-codebook error probability, or whether the forward or the reverse relative entropy covertness constraint are considered, the covert capacity of the noncoherent Rayleigh-fading channel is given by 
	\begin{equation}
		C_{\mathrm{a},\mathrm{F}}(\delta)=C_{\mathrm{pc},\mathrm{F}}(\delta)=C_{\mathrm{a},\mathrm{R}}(\delta)=C_{\mathrm{pc},\mathrm{R}}(\delta)=C_\star	\label{eq:covert-capacity-main}
	\end{equation}
	where
	\begin{equation}
		C_\star	\triangleq \frac{\sqrt{2(1-a_\star^2)}}{a_\star}	\bigl[a_\star-\log(1+a_\star)\bigr]
	\end{equation}
	and $a_\star$ is the unique solution in $(1/2,1)$ of the equation
	\begin{equation}
		a_\star-\log(1+a_\star)	=a_\star^2(1-a_\star).
	\end{equation}
	Numerically, $a_\star\approx0.6462$ and $C_\star\approx 0.2467$ nats.
\end{theorem}
\begin{IEEEproof}
	See Sec.~\ref{Sec_Main_Proof}.
\end{IEEEproof}

A key ingredient in our proof is the following proposition, which demonstrates that, for the noncoherent Rayleigh-fading channel, the forward relative entropy is lower-bounded by the reverse relative entropy.

\begin{Proposition} 
	\label{thm:arbitrary-ordering}
	Consider the noncoherent Rayleigh-fading channel, and assume that, for every blocklength $n$, the
secret-key alphabet $\mathcal{S}_n$ is finite. Then, for any
codebook and any distribution $P_{S_n}$ on $\mathcal{S}_n$,
the forward and reverse relative entropies satisfy
\begin{equation}
    \DF\geq \DR, \quad n\in\mathbb{Z}_+. \label{eq:main-ordering}
\end{equation}
\end{Proposition}
\begin{IEEEproof}
	See Sec. \ref{Sec_Comparision_KL}.
\end{IEEEproof}

Proposition~\ref{thm:arbitrary-ordering} implies that, for codes with finite secret-key alphabets, the forward relative entropy covertness constraint is more restrictive than the reverse relative entropy covertness constraint. Consequently, any such code satisfying the forward relative entropy constraint also satisfies the reverse relative entropy constraint. Furthermore, the per-codebook error probability constraint is more restrictive than the average error probability constraint. We thus have the orderings
\begin{IEEEeqnarray}{lCcClCl}
    C_{\mathrm{pc},\mathrm{F}}(\delta) & \leq & C_{\mathrm{a},\mathrm{F}}(\delta) & \leq & C_{\mathrm{a},\mathrm{R}}(\delta) \\
    C_{\mathrm{pc},\mathrm{F}}(\delta) & \leq & C_{\mathrm{pc},\mathrm{R}}(\delta) & \leq & C_{\mathrm{a},\mathrm{R}}(\delta).
\end{IEEEeqnarray}

To prove Theorem~\ref{Thm_Capacity}, we first use the OOK achievability scheme by Tahmasbi, Savard, and Bloch~\cite{Tahmasbi2020}, which satisfies the forward relative entropy covertness constraint, to obtain a lower bound on $C_{\mathrm{a},\mathrm{F}}(\delta)$. We then show that, for every $(n,M_n,\epsilon_n,\delta)$ code satisfying the average error probability constraint, we can find a modified secret-key distribution such that, for every $\delta'>\delta$ and all sufficiently large $n$, the same encoder and decoder yield an $(n,M_n,\sqrt{\epsilon_n},\delta')$ code satisfying the per-codebook error probability constraint (Lemma~\ref{Lem_Average_Constraint}). By letting $\delta'\downarrow\delta$, we obtain the same lower bound on $C_{\mathrm{pc},\mathrm{F}}(\delta)$. Since the achievability scheme by Tahmasbi, Savard, and Bloch uses finite secret-key alphabets (see \cite[Footnote~2]{Tahmasbi2020}), and the modification of the secret-key distribution preserves this property, Proposition~\ref{thm:arbitrary-ordering} implies that the same lower bound also applies to $C_{\mathrm{pc},\mathrm{R}}(\delta)$ and, hence, to $C_{\mathrm{a},\mathrm{R}}(\delta)$.

To derive an upper bound on $C_{\mathrm{a},\mathrm{R}}(\delta)$, we lower-bound the reverse relative entropy using the Donsker-Varadhan variational lower bound on relative entropy \cite{DonskerVaradhan1983}. Since this upper bound matches the lower bound on $C_{\mathrm{pc},\mathrm{F}}(\delta)$, the above orderings establish the covert capacity under both error probability constraints and both covertness constraints. Interestingly, our application of the Donsker-Varadhan bound yields a tight converse under the reverse relative entropy constraint, but appears to yield only trivial bounds under the forward relative entropy constraint.

\section{Proof of Proposition~\ref{thm:arbitrary-ordering}}\label{Sec_Comparision_KL}
The proof consists of two steps. First, we express the difference between the two relative entropies as
	\begin{equation}
		\DF-\DR
		=\int_0^1\theta\Lambda_n''(\theta)\dd\theta
	\end{equation}
where $\Lambda_n(\theta)=\frac{1}{\theta}\log\E_G[e^{\theta F_n(G)}]$. Second, we show that $\theta\mapsto \Lambda_n(\theta)$ is convex. The integrand is therefore nonnegative, which gives $\DF\geq \DR$. The details are as follows. 

Recall that the densities of the complex-valued channel outputs $Z_i$ are denoted by sans-serif letters $\mathsf{q}$ to distinguish them from the  densities of the received energies $|Z_i|^2$, which are denoted by regular letters. In particular, for the noncoherent Rayleigh-fading channel defined in \eqref{eq:channel}, the conditional density of $Z^n$ given the transmitted energies $a^n(m,s)$ is given by
\begin{equation}
    \mathsf{q}_{a^n(m,s)}(z^n) = \pi^{-n}\left[\prod_{i=1}^n(1+a_i(m,s))^{-1}\right]
	\exp\!\left[-\sum_{i=1}^n\frac{|z_i|^2}{1+a_i(m,s)}\right]. \label{eq:conditional-density}
\end{equation}
For the case of no transmission, this density specializes to
\begin{equation}
	\mathsf{q}_0^{ n}(z^n) = \pi^{-n}\exp\!\left(-\sum_{i=1}^n|z_i|^2\right). \label{eq:null-density}
\end{equation}
Averaging over the uniform message $M_n$ and the secret key $S_n$, Willie's marginal output density under transmission is given by
\begin{equation}
	\mathsf{q}^{n}(z^n)=\E_{S_n}\left[\frac{1}{M_n}\sum_{m=1}^{M_n}\mathsf{q}_{a^n(m,S_n)}(z^n) \right] . \label{eq:complete-mixture}
\end{equation}
For $z^n\in\mathbb{C}^n$, let $u^n= (|z_1|^2,\ldots,|z_n|^2)$. The densities of $|Z_1|^2,\ldots,|Z_n|^2$ and $Z^n$ are related as
\begin{IEEEeqnarray}{rCl}
	\mathsf{q}^{n}(z^n)
	& = & \pi^{-n}q^n(u^n)\\
	\mathsf{q}_0^{ n}(z^n)
	& = & \pi^{-n}q_0^{ n}(u^n).
\end{IEEEeqnarray}
It follows that
\begin{IEEEeqnarray}{rCl}
	D(\mathsf{Q}^{n}\|\mathsf{Q}_0^{ n})
	& = & D(Q^n\|Q_0^{ n})\\
	D(\mathsf{Q}_0^{ n}\|\mathsf{Q}^{n})
	& = & D(Q_0^{ n}\|Q^n).
\end{IEEEeqnarray}

We next express the forward and reverse relative entropies as
\begin{IEEEeqnarray}{rCl}
	\DF & = & D(\mathsf{Q}^{n}\|\mathsf{Q}_0^{ n})
	=\int \mathsf{q}^{n}(z^n)	\log\frac{\mathsf{q}^{n}(z^n)}{\mathsf{q}_0^{ n}(z^n)}\dd z^n \IEEEeqnarraynumspace \label{Def_DF}\\
	\DR & = & D(\mathsf{Q}_0^{ n}\|\mathsf{Q}^{n})
	=\int \mathsf{q}_0^{ n}(z^n) \log\frac{\mathsf{q}_0^{ n}(z^n)}{\mathsf{q}^{n}(z^n)}\dd z^n. \IEEEeqnarraynumspace \label{Def_DR}
\end{IEEEeqnarray}
By \eqref{eq:conditional-density} and \eqref{eq:null-density}, we have
\begin{equation}	
	\frac{\mathsf{q}_{a^n(m,s)}(z^n)}{\mathsf{q}_0^{ n}(z^n)}
	=	\exp\left\{\sum_{i=1}^n\left(-\log(1+a_i(m))	+ \frac{a_i(m)}{1+a_i(m)}|z_i|^2	\right)	\right\}  \label{eq:likelihood-ratio}
\end{equation}
The log-likelihood ratio (LLR) can thus be written as 
\begin{IEEEeqnarray}{lCl}
	\ell_n(z^n)
	&=&
	\log \frac{\mathsf{q}^{n}(z^n)}{\mathsf{q}_0^{ n}(z^n)} \nonumber\\
	&=&	\log\E_{S_n}\!\left[	\frac{1}{M_n}\sum_{m=1}^{M_n} \frac{\mathsf{q}_{a^n(m,S_n)}(z^n)}{\mathsf{q}_0^{ n}(z^n)} \right] \nonumber\\
	&=&	\log\E_{S_n}\!\left[	\frac{1}{M_n}\sum_{m=1}^{M_n}
		\exp\!\left\{\sum_{i=1}^n \left[ -\log(1+a_i(m,S_n))+\frac{a_i(m,S_n)}{1+a_i(m,S_n)}|z_i|^2 \right]\right\} \right].
	\IEEEeqnarraynumspace\label{eq:Def_ell}
\end{IEEEeqnarray}
Denoting the expectation under $\mathsf{Q}_0^{ n}$ by $\E_0$ and the expectation under $\mathsf{Q}^n$ by $\E_{\mathsf{Q}^n}$, we can then express the forward and reverse relative entropies as
\begin{IEEEeqnarray}{lCl}
    \DF & = & \E_{\mathsf{Q}^n}\left[\ell_n(Z^n)\right]\\
    \DR & = & -\E_0\left[\ell_n(Z^n)\right].
\end{IEEEeqnarray}

To prove the proposition, we first show in Appendix~\ref{app:infinite_energy} that, if the average transmit energy is infinite, i.e., if
\begin{equation}
\frac{1}{M_n} \sum_{m=1}^{M_n} \sum_{i=1}^n \E_{S_n}[a_i(m,S_n)] = \infty
\end{equation}
then the forward relative entropy $\DF$ is infinite, too. In this case, the inequality $\DF \geq \DR$ holds trivially and Proposition~\ref{thm:arbitrary-ordering} follows. In the rest of the proof, we therefore assume that
\begin{equation}
\label{eq:finite-energy}
\frac{1}{M_n} \sum_{m=1}^{M_n} \sum_{i=1}^n \E_{S_n}[a_i(m,S_n)] < \infty.
\end{equation}
The following auxiliary results will be used throughout.

\begin{lemma} \label{Lem_llr-properties}
	Assume that \eqref{eq:finite-energy} holds. Then, the log-likelihood ratio $\ell_n(Z^n)$ has the following properties:
	\begin{enumerate}
    \item For every $z^n$,
		\begin{equation}
			c_n\leq\ell_n(z^n)\leq\beta_{\max}\sum_{i=1}^n|z_i|^2\leq\sum_{i=1}^n|z_i|^2,
			\label{eq:llr-bounds}
		\end{equation}
		where
		\begin{IEEEeqnarray}{rCl}
			c_n& \triangleq & \log\E_{S_n}\left[\frac{1}{M_n}\sum_{m=1}^{M_n}	\prod_{i=1}^n(1+a_i(m,S_n))^{-1}\right],\label{eq:cn-definition}\\			
			\beta_{\max}& \triangleq &\max_{\substack{1\leq i\leq n \\ m\in\mathcal{M}_n\\ s\in\mathcal{S}_n}}\frac{a_i(m,s)}{1+a_i(m,s)}.\label{eq:beta-max}
		\end{IEEEeqnarray}
        The maximum in \eqref{eq:beta-max} exists because, for every blocklength $n$, the sets $\{1,\ldots,n\}$, $\mathcal{M}_n$, and $\mathcal{S}_n$ are finite. Since $0\leq a_i(m,s)<\infty$ for every pair $(m,s)$, we have that $0\leq \beta_{\max}<1$. Similarly, we have $-\infty<c_n\leq 0$, because $(1+a_i(m,S_n))^{-1} \in (0,1]$ almost surely, and because the expected value of a strictly positive random is positive, too.
		\item Under no transmission, $\E_0[|\ell_n(Z^n)|]<\infty$.		
		\item Under transmission, $\E_{\mathsf{Q}^{n}}[|\ell_n(Z^n)|]<\infty$.
		\item There exists an $\varepsilon>0$ such that $\E_0[e^{\theta\ell_n(Z^n)}]<\infty$, for $\theta\in(-\varepsilon,1+\varepsilon)$.
	\end{enumerate}
\end{lemma}
\begin{IEEEproof}
	See Appendix \ref{Appendix_Lem_llr}.
\end{IEEEproof}

\subsection{$\DF-\DR$ by exponential tilting}

By the definition of $\ell_n(z^n)$ in \eqref{eq:Def_ell}, we have
\begin{equation}
	\mathsf{q}^{n}(z^n)=\mathsf{q}_0^{ n}(z^n)e^{\ell_n(z^n)}.	\label{eq:change-measure-density}
\end{equation}
Together with Parts~1) and 2) of Lemma~\ref{Lem_llr-properties}, this yields
\begin{equation}
	\E_0[e^{\ell_n(Z^n)}|\ell_n(Z^n)|]	=\E_{\mathsf{q}^{n}}[|\ell_n(Z^n)|]<\infty.
\end{equation}
Moreover, both $\ell_n(Z^n)$ and $e^{\ell_n(Z^n)}\ell_n(Z^n)$ are absolutely integrable under $\mathsf{Q}_0^{ n}$. Substituting \eqref{eq:change-measure-density} into \eqref{Def_DF} gives
\begin{IEEEeqnarray}{lCl}
	\DF & = & \int \mathsf{q}^{n}(z^n)\ell_n(z^n)\dd z^n\nonumber\\
	 & = & \int \mathsf{q}_0^{ n}(z^n) e^{\ell_n(z^n)}\ell_n(z^n)\dd z^n\nonumber\\
	 & = & \E_0[e^{\ell_n(Z^n)}\ell_n(Z^n)].	\IEEEeqnarraynumspace \label{eq:change-measure}
\end{IEEEeqnarray}
Together with \eqref{Def_DR}, this yields
\begin{IEEEeqnarray}{rCl}
	-\DR & = & \E_0[\ell_n(Z^n)]=\E_0\!\left[\left.\frac{\partial}{\partial\theta}e^{\theta\ell_n(Z^n)}\right|_{\theta=0}\right],\nonumber\\
	\DF & = & \E_0[e^{\ell_n(Z^n)}\ell_n(Z^n)]=\E_0\!\left[\left.\frac{\partial}{\partial\theta} 	e^{\theta\ell_n(Z^n)}\right|_{\theta=1}	\right]. \IEEEeqnarraynumspace \label{eq:two-weights}
\end{IEEEeqnarray}
To interpolate between these two quantities, we replace the full likelihood-ratio weight $e^{\ell_n(z^n)}$ with the intermediate exponential weight $e^{\theta\ell_n(z^n)}$. This leads to the unnormalized density
\begin{IEEEeqnarray}{lCl}
	\widetilde{\mathsf{q}}_{n,\theta}(z^n) & = & \mathsf{q}_0^{ n}(z^n)e^{\theta\ell_n(z^n)}\nonumber\\
	 & = & \mathsf{q}_0^{ n}(z^n) 
	 	\left(\frac{\mathsf{q}^{n}(z^n)}{\mathsf{q}_0^{ n}(z^n)}\right)^\theta\nonumber\\
	 & = & \bigl(\mathsf{q}_0^{ n}(z^n)\bigr)^{1-\theta}\mathsf{q}^{n}(z^n)^\theta.	\IEEEeqnarraynumspace \label{eq:unnormalized}
\end{IEEEeqnarray}
At the two endpoints, we have $\widetilde{\mathsf{q}}_{n,0}(\cdot)=\mathsf{q}_0^{ n}(\cdot)$ and $\widetilde{\mathsf{q}}_{n,1}(\cdot)=\mathsf{q}^{n}(\cdot)$. To normalize $\widetilde{\mathsf{q}}_{n,\theta}(\cdot)$ for $0<\theta<1$, we introduce the normalizing factor
\begin{IEEEeqnarray}{lCl}
	\psi_n(\theta) & = & \int \widetilde{\mathsf{q}}_{n,\theta}(z^n)\dd z^n\nonumber\\
	 & = & \E_0[e^{\theta\ell_n(Z^n)}]\nonumber\\
	 & = & \int  \bigl(\mathsf{q}_0^{ n}(z^n)\bigr)^{1-\theta}\mathsf{q}^{n}(z^n)^\theta\dd z^n \nonumber\\
	 & > & 0	\IEEEeqnarraynumspace \label{eq:Z}
\end{IEEEeqnarray}
where the last step follows because the integrand is positive. Part~3) of Lemma~\ref{Lem_llr-properties} further yields that $\psi_n(\theta)<\infty$ for $\theta\in(-\varepsilon,1+\varepsilon)$. Since both $\mathsf{q}_0^{ n}(\cdot)$ and $\mathsf{q}^{n}(\cdot)$ are probability densities, we obtain
\begin{IEEEeqnarray}{rCl}
	\psi_n(0) & = & \int 	\mathsf{q}_0^{ n}(z^n)\,\mathrm{d}z^n =1,	\nonumber\\
	\psi_n(1) & = & \int 	\mathsf{q}^{n}(z^n)\,\mathrm{d}z^n =1.	\IEEEeqnarraynumspace \label{eq:Z-endpoints}
\end{IEEEeqnarray}
For $0<\theta<1$, Jensen's inequality yields that
\begin{equation}
	0<\psi_n(\theta)
	=\E_0\left[	\left(e^{\ell_n(Z^n)}\right)^\theta	\right]
	\leq \left(	\E_0\left[e^{\ell_n(Z^n)}\right]\right)^\theta
	=1.	\label{eq:Z-bound}
\end{equation}
Thus, $0<\psi_n(\theta)\leq 1$ for all $\theta\in[0,1]$. We can now define the normalized exponentially tilted density as
\begin{equation}
	\mathsf{q}_{n,\theta}(z^n)=
	\frac{\mathsf{q}_0^{ n}(z^n)e^{\theta\ell_n(z^n)}}{\psi_n(\theta)}.	\label{eq:tilted-density}
\end{equation}
Since $0<\psi_n(\theta)<\infty$, $\log \psi_n(\theta)$ is finite. We thus define
\begin{IEEEeqnarray}{lCl}
	K_n(\theta) & \triangleq & \log \psi_n(\theta) \nonumber\\
	 & = & \log\E_0[e^{\theta\ell_n(Z^n)}]\nonumber\\
	 & = & \log\int \bigl(\mathsf{q}_0^{ n}(z^n)\bigr)^{1-\theta}\mathsf{q}^{n}(z^n)^\theta\dd z^n.	\IEEEeqnarraynumspace \label{eq:arbitrary-codebook-K-definition}
\end{IEEEeqnarray}
The next lemma concerns the derivatives of $\psi_n(\cdot)$ and $K_n(\cdot)$.
 
\begin{lemma} \label{lem:K-regularity}  
	Choose $\varepsilon>0$ as in Lemma~\ref{Lem_llr-properties} to ensure that $(1+\varepsilon)\beta_{\max}<1$ (which is possible by Part~1) of Lemma~\ref{Lem_llr-properties}). Then, the following statements hold:
	\begin{enumerate}
		\item For every positive integer $k\in\mathbb{Z}_{+}$, the $k$-th derivative of $\psi_n(\cdot)$ exists on $(-\varepsilon,1+\varepsilon)$ and is given by
		\begin{equation}
			\psi_n^{(k)}(\theta)
			=\E_0\!\left[\ell_n^k(Z^n) e^{\theta\ell_n(Z^n)}\right].
		\end{equation}
		Each derivative $\psi_n^{(k)}(\cdot)$ is finite and continuous on $\theta\in (-\varepsilon,1+\varepsilon)$.
		\item For every positive integer $k$, $K_n(\theta)=\log \psi_n(\theta)$ has a finite and continuous $k$-th derivative on $(-\varepsilon,1+\varepsilon)$. The endpoint derivatives $K_n'(0)$ and $K_n'(1)$ exist  and are finite.		
	\end{enumerate}
\end{lemma}
\begin{IEEEproof}
	See Appendix \ref{Appendix_Lem_K-regularity}.
\end{IEEEproof} 

By Part~2) of Lemma~\ref{lem:K-regularity}, $K_n'(\cdot)$ exists. We thus have
\begin{IEEEeqnarray}{lCl}
	K_n'(\theta) & = & \frac{\psi_n'(\theta)}{\psi_n(\theta)}\nonumber\\
	 & = & \frac{\E_0[\ell_n(Z^n)e^{\theta\ell_n(Z^n)}]}{\E_0[e^{\theta\ell_n(Z^n)}]}\nonumber\\
	 & = & \int \ell_n(z^n) \frac{\mathsf{q}_0^{ n}(z^n)e^{\theta\ell_n(z^n)}}{\psi_n(\theta)}\dd z^n\nonumber\\
	 & = & \E_{\mathsf{q}_{n,\theta}}[\ell_n(Z^n)]	\IEEEeqnarraynumspace \label{eq:Kprime}
\end{IEEEeqnarray}
where the second equality follows from Part~1) of Lemma~\ref{lem:K-regularity}; the last step is by \eqref{eq:tilted-density}.
The endpoint derivatives $K_n'(0)$ and $K_n'(1)$ exist and are finite by Lemma~\ref{lem:K-regularity}-2). Evaluating \eqref{eq:Kprime} at the two endpoints, and using \eqref{eq:Z-endpoints}, gives
\begin{IEEEeqnarray}{rCl}
	K_n(0) & = & \log \psi_n(0)=0, \IEEEeqnarraynumspace \label{eq:K-endpoint1}\\
	K_n(1) & = & \log \psi_n(1)=0, \IEEEeqnarraynumspace \label{eq:K-endpoint2}\\
	K_n'(0) & = & \E_0[\ell_n(Z^n)]=-\DR,  \IEEEeqnarraynumspace \label{eq:K-endpoint3}\\
	K_n'(1) & = & \E_{\mathsf{q}^{n}}[\ell_n(Z^n)]=\DF.  \IEEEeqnarraynumspace \label{eq:K-endpoint4}
\end{IEEEeqnarray}

Since $K_n(0)=0$ and $\theta\mapsto K_n'(\theta)$ is continuous on $[0,1]$ by Part~2) of Lemma~\ref{lem:K-regularity}, the fundamental	theorem of calculus gives
\begin{equation}
	\frac{K_n(\theta)}{\theta}
	=\frac{1}{\theta}\int_0^\theta K_n'(t)\dd t,
	\qquad 0<\theta\leq 1.	\label{eq:secant-slope}
\end{equation}
In particular,
\begin{equation}
	\lim_{\theta\downarrow0}\frac{K_n(\theta)}{\theta}
	=K_n'(0)=-\DR. \label{eq:normalized-zero-limit}
\end{equation}
Define the continuous function
\begin{equation}
	\Lambda_n(\theta)\triangleq 
	\begin{cases}
		K_n(\theta)/\theta,&0<\theta\leq 1,\\[1ex]
		K_n'(0),&\theta=0.
	\end{cases}
	\label{Def_lamda}
\end{equation}
Substituting $t=b\theta$ in \eqref{eq:secant-slope}	then gives
\begin{equation}
	\Lambda_n(\theta)
	=\int_0^1K_n'(b\theta)\dd b,
	\qquad 0\leq \theta\leq 1,
\end{equation}
where the identity at $\theta=0$ follows from $\Lambda_n(0)=K_n'(0)$. Then
\begin{IEEEeqnarray}{rCl}
	\Lambda_n'(\theta) & = & \int_0^1 b K_n''(b\theta)\dd b <\infty \nonumber\\
	\Lambda_n''(\theta) & = & \int_0^1 b^2 K_n'''(b\theta)\dd b<\infty
	\IEEEeqnarraynumspace \label{eq:Lambda-C2}
\end{IEEEeqnarray}
This is because $\theta\mapsto K_n''(\theta)$ and $\theta\mapsto K_n'''(\theta)$ are continuous and bounded on $[0,1]$ by Part~2) of Lemma~\ref{lem:K-regularity}; and for $b,\theta\in[0,1]$, 
\begin{IEEEeqnarray}{rCl}
	|bK_n''(b\theta)| & \leq & \sup_{t\in[0,1]}|K_n''(t)|<\infty,\IEEEeqnarraynumspace\\
	|b^2K_n'''(b\theta)| & \leq & \sup_{t\in[0,1]}|K_n'''(t)|<\infty.\IEEEeqnarraynumspace
\end{IEEEeqnarray}
Thus, $\Lambda_n'(\cdot)$ and $\Lambda_n''(\cdot)$ are finite and continuous on $[0,1]$. In particular, by \eqref{eq:Lambda-C2},
\begin{IEEEeqnarray}{rCl}
	\Lambda_n'(0)
 & = & \frac{1}{2}K_n''(0),\IEEEeqnarraynumspace\\
	\Lambda_n''(0)
 & = & \frac{1}{3}K_n'''(0).\IEEEeqnarraynumspace
\end{IEEEeqnarray}
By the definition of $\Lambda_n(\cdot)$ in \eqref{Def_lamda} and $K_n(1)=0$ given in \eqref{eq:K-endpoint2}, we have $\Lambda_n(0)=-\DR$, $\Lambda_n(1)=K_n(1)=0$, and
\begin{IEEEeqnarray}{rCl}
	\Lambda_n'(\theta) & = & \frac{\theta K_n'(\theta)-K_n(\theta)}{\theta^2},\quad 0<\theta\leq 1,\nonumber\\
	\Lambda_n'(1) & = & K_n'(1)-K_n(1)=K_n'(1)=\DF.	\IEEEeqnarraynumspace \label{eq:Lambda-right-derivative}
\end{IEEEeqnarray}
Furthermore, by Part~2) of Lemma~\ref{lem:K-regularity}-2) and the integral representations in \eqref{eq:Lambda-C2}, $\Lambda_n(\cdot)$ has continuous first and second derivatives on $[0,1]$. Integration by parts is therefore valid and $\DF-\DR$ can be written as 
\begin{IEEEeqnarray}{lCl}
	\DF-\DR & = & \Lambda_n'(1)+\Lambda_n(0)\nonumber\\
	 & = & \Lambda_n'(1)-[\Lambda_n(1)-\Lambda_n(0)]\nonumber\\
	 & = & \int_0^1 \theta\Lambda_n''(\theta)\dd\theta.	\IEEEeqnarraynumspace \label{eq:normalized-curvature}
\end{IEEEeqnarray}

\subsection{The convexity of $\Lambda_n(\cdot)$} \label{sec:nonnegative}
We next show that $\theta\mapsto \Lambda_n(\theta)$ is convex on $[0,1]$, which implies that the integral on the right-hand side of \eqref{eq:normalized-curvature} is positive. To this end, we use the following lemma.

\begin{lemma}[{\cite[Theorem~1]{Chen2026}}]	\label{lem:Chen}
	Let $G\sim\mathcal{N}(0,I_d)$ and let $F:\mathbb{R}^d\to\mathbb{R}$ be a finite-valued convex function.
	If
	\begin{equation}
		\E[e^{\theta F(G)}]<\infty\qquad\text{for every }\theta>0,
	\end{equation}
	then $\theta\mapsto \theta^{-1}\log\E[e^{\theta F(G)}]$ is convex on $(0,\infty)$.
\end{lemma}
Note that this lemma is a special case of  the classical Bou\'e-Dupuis variational formula \cite{BoueDupuis1998}, obtained by a change of variables. To apply Lemma \ref{lem:Chen} to $\Lambda(\cdot)$, we show that it satisfies the lemma's conditions for $\theta\in(0,1]$. We then use Lemma~\ref{lem:convex-Lipschitz-approximation} below to approximate it by a function that satisfies the lemma's conditions for all $\theta>0$. Specifically, we first show that $\Lambda_n(\cdot)$ satisfies the following properties:
\begin{enumerate}
	\item $\Lambda_n(\cdot)$ can be written as
	\begin{equation}
		\Lambda_n(\theta)
		=\frac{1}{\theta}\log\E_G[e^{\theta F_n(G)}],
		\qquad 0<\theta\leq 1
	\end{equation}
    for the Gaussian random variable $G\sim\mathcal{N}(0,I_{2n})$.
	\item The function	$F_n:\mathbb{R}^{2n}\to\mathbb{R}$ is convex.
	\item $\E_G[e^{\theta F_n(G)}]<\infty$	for every $\theta\in(0,1]$.
\end{enumerate}
\subsubsection*{Proof of 1)} Let $u_i= |z_i|^2$, $i=1,\ldots,n$. By \eqref{eq:Def_ell}, we have
	\begin{IEEEeqnarray}{lCl}
		\ell_n(z^n)
		&=&\log\E_{M,S_n}\!\left[e^{g_{M,S_n}(u^n)}\right]\nonumber\\
		&=&\log\E_{S_n}\left[\frac{1}{M_n}\sum_{m=1}^{M_n}e^{g_{m,S_n}(u^n)}\right],
	\end{IEEEeqnarray}
	where
	\begin{equation}
		g_{m,s}(u^n)=\sum_{i=1}^n	\left[	-\log(1+a_i(m,s))	+\frac{a_i(m,s)}{1+a_i(m,s)}u_i	\right].
	\end{equation}
    Under $\mathsf{Q}_0^{ n}$, the received energies $U_i=|Z_i|^2$, $i=1,\ldots,n$, are independent and exponentially distributed, so they can be represented as 
	\begin{equation}
		U_i	\overset{d}{=}	\frac{G_{2i-1}^2+G_{2i}^2}{2}
		 \label{eq:def_U}
	\end{equation}
    where $G_1,\ldots,G_{2n}$ are independent and identically distribution (i.i.d.) zero-mean, unit-variance Gaussian random variables. Define 
	\begin{IEEEeqnarray}{lCl}
		F_n(g^{2n})
		& \triangleq &\log\E_{S_n}\left[\frac{1}{M_n} \sum_{m=1}^{M_n}e^{\zeta_{m,S_n}(g^{2n})}\right]
		\IEEEeqnarraynumspace\label{eq:Gaussian-mixture-F}
	\end{IEEEeqnarray}
	where
	\begin{equation}
		\zeta_{m,s}(g^{2n})
		\triangleq -\sum_{i=1}^n\log(1+a_i(m,s))	+\frac{1}{2}\sum_{i=1}^n\frac{a_i(m,s)}{1+a_i(m,s)}	\left(g_{2i-1}^2+g_{2i}^2\right).
	\end{equation}
	Consequently,
	\begin{equation}
		\Lambda_n(\theta)
		=\frac{1}{\theta}\log\E_0[e^{\theta\ell_n(Z^n)}]
		=\frac{1}{\theta}\log\E_{G^{2n}}[e^{\theta F_n(G^{2n})}],
		\qquad 0<\theta\leq 1 \label{eq:Lambda-Gaussian}
	\end{equation}
	where $G^{2n}$ is a standard Gaussian vector, as required by Lemma~\ref{lem:Chen}.

\subsubsection*{Proof of 2)} For every message-key pair $(m,s)$, we have that $g^{2n}\mapsto \zeta_{m,s}(g^{2n})$ is a convex function on $\mathbb{R}^{2n}$. It then follows from the monotonicity of the logarithm and the exponential function and Hölder's inequality that $g^{2n}\mapsto F_n(g^{2n})$ is convex on $\mathbb{R}^{2n}$, too.
\subsubsection*{Proof of 3)} By the definition of $\beta_{\max}$ in \eqref{eq:beta-max}, we have
	\begin{equation}
		\zeta_{m,s}(g^{2n})
		\leq \sum_{i=1}^n\frac{a_i(m,s)}{1+a_i(m,s)}u_i
		\leq \beta_{\max}\sum_{i=1}^nu_i
	\end{equation}	
    for $u_i = g_{2i-1}^2+g_{2i}^2$. It follows that
	\begin{IEEEeqnarray}{lCl}
		\exp\left(F_n(g^{2n})\right) = \E_{S_n}\!\left[\frac{1}{M_n}\sum_{m=1}^{M_n}e^{\zeta_{m,S_n}(g^{2n})}\right] & \leq & \exp\left(\beta_{\max}\sum_{i=1}^nu_i\right).	\IEEEeqnarraynumspace \label{eq:Upper}
	\end{IEEEeqnarray}	
	Applying this bound, and evaluating the moment generating function of independent, exponentially distributed, random variables, we obtain for $\theta>0$ with $\theta\beta_{\max}<1$
	\begin{IEEEeqnarray}{lCl}
	\E_{G^{2n}}[e^{\theta F_n(G^{2n})}] & \leq & \E_{U^n}\left[e^{\theta\beta_{\max}\sum_{i=1}^nU_i}\right]	\nonumber\\
	 & = & \prod_{i=1}^n	\E_G[e^{\theta\beta_{\max}U_i}]	\nonumber\\
	 & = & (1-\theta\beta_{\max})^{-n}.	\IEEEeqnarraynumspace \label{eq:Fn-moment}
\end{IEEEeqnarray}
	Since $\beta_{\max}<1$, the expectation is finite for every $\theta\in(0,1]$. Furthermore, for $\theta=0$, we have that $\E_G[e^{\theta F_n(G)}]=1$. Therefore, $\E_G[e^{\theta F_n(G)}]<\infty$ for every $\theta\in[0,1]$.

The proofs above establish that $F_n(\cdot)$ is convex and $\E_G[e^{\theta F_n(G)}]<\infty$ for $\theta\in(0,1]$. To be able to apply Lemma~\ref{lem:Chen}, and ultimately demonstrate that $\theta\mapsto\Lambda_n(\theta)$ is convex on $[0,1]$, we use the following result from convex analysis.

\begin{lemma}[{\cite[Lemma~2]{Chen2026}}] \label{lem:convex-Lipschitz-approximation}
	Assume that $F(\cdot)$ is a convex function on $\mathbb{R}^n$. There exists a sequence of convex and Lipschitz functions $\{F_r(\cdot)\}_{r\geq 1}$ on $\mathbb{R}^n$ such that $F_r(\cdot)\leq F_{r+1}(\cdot)$, $F_r(x)=F(x)$ for every $\|x\|\leq r$, and $F_r(x)\leq F(x)$ for every $\|x\|\geq r$.
\end{lemma}
Lemma~\ref{lem:convex-Lipschitz-approximation} is a direct consequence of the existence of supporting affine functions and the boundedness of subgradients on compact subsets of the interior of the domain \cite[Ths.~23.4 \& 24.7]{Rockafellar1970}.
    
By the convexity of $F_n(\cdot)$ established above and Lemma~\ref{lem:convex-Lipschitz-approximation}, there exists a sequence of convex, globally Lipschitz functions $F_{n,R}(\cdot)$ such that $F_{n,R}(\cdot)\leq F_n(\cdot)$ and $F_{n,R}(\cdot)\nearrow F_n(\cdot)$ pointwise as $R\to\infty$.
Thus, for each fixed $\theta\in(0,1]$, $e^{\theta F_{n,R}(G)} 	\nearrow e^{\theta F_n(G)}$. Moreover, by \eqref{eq:Upper} and Part~3) of Lemma~\ref{Lem_llr-properties}, we have $0<\E_{G^{2n}}[e^{\theta F_n(G^{2n})}]<\infty$ for $\theta\in[0,1]$. The monotone convergence theorem thus yields
\begin{equation}
	\E_G[e^{\theta F_{n,R}(G)}]
	\to
	\E_G[e^{\theta F_n(G)}] \quad \text{as $R\to\infty$.} \label{eq:F_trans}
\end{equation}

We next apply Lemma~\ref{lem:Chen} to the convex Lipschitz approximations $F_{n,R}(\cdot)$. Indeed, for each fixed $R$, the global Lipschitz property implies that there exists a finite constant $C_{n,R}$ such that
\begin{equation}
	F_{n,R}(g^{2n})\leq F_{n,R}(0)+C_{n,R}\|g^{2n}\|,
	\qquad g^{2n}\in\mathbb{R}^{2n}.
\end{equation}
Since $G^{2n}$ is standard Gaussian vector, for $\theta>0$ we have
\begin{equation}
	\E_{G^{2n}}[e^{\theta F_{n,R}(G^{2n})}]
	\leq e^{\theta F_{n,R}(0)}\E_{G^{2n}}[e^{\theta C_{n,R}\|G^{2n}\|}].
\end{equation}
The approximation $F_{n,R}(\cdot)$ is finite at zero. Indeed, by Lemma~\ref{lem:convex-Lipschitz-approximation}, we have
	$F_{n,R}(g)=F_n(g)$ whenever $\|g\|\leq R$.
In particular,
\begin{equation}
	F_{n,R}(0)
	=F_n(0)
	=\log\E_{S_n}\left[	\frac{1}{M_n}\sum_{m=1}^{M_n}\prod_{i=1}^n(1+a_i(m,S_n))^{-1}\right]
\end{equation}
which is finite because $0<(1+a_i(m,s))^{-1}\leq 1$ for every $m$ and $s$.
 

Since $(\theta C_{n,R}-\|g^{2n}\|/2)^2 \geq 0$, we can further bound
\begin{equation}
	\theta C_{n,R}\|g^{2n}\| \leq \theta^2 C_{n,R}^2+\frac{\|g^{2n}\|^2}{4}
\end{equation}
to obtain
\begin{IEEEeqnarray}{lCl}
	\E_{G^{2n}}\!\left[e^{\theta C_{n,R}\|G^{2n}\|}\right] & \leq & e^{\theta^2 C_{n,R}^2}	\E_G[e^{\|G^{2n}\|^2/4}]\nonumber\\
 & = & 2^n e^{\theta^2 C_{n,R}^2} \IEEEeqnarraynumspace \label{eq:EG_eC}
\end{IEEEeqnarray}
which is finite. In \eqref{eq:EG_eC}, the second step follows because $G_1,\ldots,G_{2n}$ are i.i.d.\ standard Gaussian random variables, so
\begin{IEEEeqnarray}{lCl}
	\E_{G^{2n}}\!\left[e^{\|G^{2n}\|^2/4}\right] & = & \prod_{j=1}^{2n}\E\!\left[e^{G_j^2/4}\right]\nonumber\\
	& = & \left(\frac{1}{\sqrt{2\pi}}\int_{\mathbb{R}}e^{-g^2/4}\,\mathrm{d}g \right)^{2n}\nonumber\\
	& = & 2^n.\IEEEeqnarraynumspace
\end{IEEEeqnarray}  
We conclude that
\begin{equation}
	\E_{G^{2n}}[e^{\theta F_{n,R}(G^{2n})}]
	\leq	e^{\theta F_{n,R}(0)}	\E_{G^{2n}}\!\left[e^{\theta C_{n,R}\|G^{2n}\|}\right]
	<\infty.
\end{equation}
Thus, each $F_{n,R}(\cdot)$ satisfies the convexity and exponential integrability required by \cite[Theorem~1]{Chen2026}. We thus obtain that $\Lambda_{n,R}(\theta)=\frac{1}{\theta}\log\E_G[e^{\theta F_{n,R}(G)}]$, $\theta>0$ is convex on $(0,\infty)$. We next transfer this convexity to $\Lambda_n(\cdot)$ on the required interval. By \eqref{eq:F_trans}, as $R\to\infty$,
\begin{equation}
	\Lambda_{n,R}(\theta)
	\to \Lambda_n(\theta) = 
	\frac{1}{\theta}\log\E_G[e^{\theta F_n(G)}]<\infty, 
	\qquad 0<\theta\leq 1.
\end{equation}
For every $\theta_1,\theta_2\in(0,1]$ and $\alpha\in[0,1]$, the convexity of $\Lambda_{n,R}$ yields
\begin{equation}
	\Lambda_{n,R}\bigl(\alpha\theta_1+(1-\alpha)\theta_2\bigr)
	\leq \alpha\Lambda_{n,R}(\theta_1)+(1-\alpha)\Lambda_{n,R}(\theta_2).
\end{equation}
Taking $R\to\infty$ and using the established pointwise convergence at all three arguments, we obtain
\begin{equation}
	\Lambda_n\bigl(\alpha\theta_1+(1-\alpha)\theta_2\bigr)
	\leq \alpha\Lambda_n(\theta_1)+(1-\alpha)\Lambda_n(\theta_2).
\end{equation}
Hence, $\Lambda_n$ is convex on $(0,1]$. Since $K_n(0)=0$ and $\theta\mapsto K_n(\theta)$ is differentiable at zero by Part~2) of Lemma~\ref{lem:K-regularity},  we have
\begin{equation}
	\lim_{\theta\downarrow0}\Lambda_n(\theta)
	=\lim_{\theta\downarrow0} \frac{K_n(\theta)-K_n(0)}{\theta}
	=K_n'(0)=\Lambda_n(0).
\end{equation}
Thus, $\theta\mapsto\Lambda_n(\theta)$ is continuous at zero,  which extends its convexity from $(0,1]$ to $[0,1]$.

As established in \eqref{eq:Lambda-C2}, $\Lambda_n(\cdot)$ has continuous first and second derivatives on $[0,1]$. Its convexity therefore implies
\begin{equation}
	\Lambda_n''(\theta)\geq 0,
	\qquad 0<\theta<1.
\end{equation}
Combining this with \eqref{eq:normalized-curvature} gives
\begin{equation}
	\DF-\DR
	=\int_0^1\theta\Lambda_n''(\theta)\dd\theta
	\geq 0.
\end{equation}

\section{Proof of Theorem \ref{Thm_Capacity} }\label{Sec_Main_Proof}

\subsection{Proof Outline}
\label{sub:outline}
As mentioned in Section~\ref{sec:main-result}, we have the orderings 
\begin{IEEEeqnarray}{lClClCl}
    C_{\mathrm{pc},\mathrm{F}}(\delta) & \leq & C_{\mathrm{a},\mathrm{F}}(\delta) & \leq & C_{\mathrm{a},\mathrm{R}}(\delta) \label{eq:ordering1}\\
    C_{\mathrm{pc},\mathrm{F}}(\delta) & \leq & C_{\mathrm{pc},\mathrm{R}}(\delta) & \leq & C_{\mathrm{a},\mathrm{R}}(\delta).\label{eq:ordering2}
\end{IEEEeqnarray}

A lower bound on $C_{\mathrm{a},\mathrm{F}}(\delta)$ follows from the achievability bound by Tahmasbi, Savard, and Bloch~\cite{Tahmasbi2020} based on OOK channel inputs; see Section~\ref{Sec_Achievability}. In order to show that the same bound also applies to the per-codebook error probability constraint, we use the following expurgation argument:

\begin{lemma}	\label{Lem_Average_Constraint}
	Recall the definitions of the per-codebook error probability $P_{\text{e}}^{(n)}(s)$ and the average error probability $P_{\text{e}}^{(n)}$ in \eqref{eq:reliability1_pc} and \eqref{eq:reliability1}. consider a $(n,M_n,\epsilon_n,\delta)$ code with secret-key distribution $P_{S_n}$ satisfying $P_{\text{e}}^{(n)}=\E_{S_n}[P_{\text{e}}^{(n)}(S_n)]\leq\epsilon_n$ and $\DF\leq\delta$. Then, there exists a modified secret-key $\tilde{S}_n$ having distribution $P_{\tilde{S}_n}$ taking value in $\tilde{\mathcal{S}}_n$, such that the same encoder, decoder, and number of messages satisfy $P_{\text{e}}^{(n)}(s)\leq\sqrt{\epsilon_n}$ for all $s\in\tilde{\mathcal{S}}_n$. Moreover, for $0\leq \epsilon_n \leq 1/4$, Willie's new received-energy distribution
    \begin{equation}
    \tilde{Q}^n(u^n) = \E_{\tilde{S}_n}\!\left[\frac{1}{M_n}\sum_{m=1}^{M_n} Q_{a^n(m,\tilde{S}_n)}\right]
    \end{equation}
    satisfies 
	\begin{equation}
		\D(\tilde{Q}^n\|Q_0^{ n})
		\leq\frac{\delta+\Hb(\sqrt{\epsilon_n})}{1-\sqrt{\epsilon_n}}
		\label{eq:expurgation-forward-kl}
	\end{equation}
	where $\Hb(\cdot)$ denotes the binary entropy function.
\end{lemma}
\begin{IEEEproof}
	See Appendix~\ref{Appendix_Lem_AverageCons}.
\end{IEEEproof}

If $\epsilon_n \to 0$ as $n\to\infty$, then the right-hand side of \eqref{eq:expurgation-forward-kl} tends to $\delta$. Lemma~\ref{Lem_Average_Constraint} thus implies that, for every $(n,M_n,\epsilon_n,\delta)$ code satisfying the average error probability constraint, we can find a modified secret key $\tilde{S}_n$ such that, for every $\delta'>\delta$ and sufficiently large $n$, the same encoder and decoder yields a $(n,M_n,\sqrt{\epsilon_n},\delta')$ code satisfying the per-codebook error probability constraint. It follows that every lower bound on $C_{\mathrm{a},\mathrm{F}}(\delta)$ is also a lower bound $C_{\mathrm{pc},\mathrm{F}}(\delta')$. Since $\delta'$ is arbitrary, we then obtain a lower bound on $C_{\mathrm{pc},\mathrm{F}}(\delta)$ upon letting $\delta'\to\delta$.

In Section~\ref{Sec_Converse}, we then derive an upper bound on $C_{\mathrm{a},\mathrm{R}}(\delta)$ that matches the lower bound. By \eqref{eq:ordering1} and \eqref{eq:ordering2}, these bounds characterize $C_{\mathrm{pc},\mathrm{F}}(\delta)=C_{\mathrm{a},\mathrm{F}}(\delta)=C_{\mathrm{pc},\mathrm{R}}(\delta)=C_{\mathrm{a},\mathrm{R}}(\delta)$ in closed form and prove the theorem.

\subsection{Achievability Proof}\label{Sec_Achievability}
A lower bound on $C_{\mathrm{a},\mathrm{F}}(\delta)$ follows by using OOK inputs; see \cite[Theorem~III.1, Eq.~(12)]{Tahmasbi2020} specialized to $\theta_{\mathrm{m}}=1$. More specifically,  \cite[Theorem~III.1, Eq.~(12)]{Tahmasbi2020} shows that
\begin{equation}
 	\liminf_{n\to\infty}\frac{\log M_n}{\sqrt{n\delta}}
 	\geq  \max_{0<a<1} \left\{\frac{\sqrt{2(1-a^2)}}{a} \bigl(a-\log(1+a)\bigr) \right\}. \label{eq:ook-achievable-constant}
\end{equation}
It can be shown that $\frac{\sqrt{2(1-a^2)}}{a} \bigl(a-\log(1+a)\bigr)$ is concave on $(0,1)$, and the unique maximizer is therefore the stationary point $a_\star$, which satisfies
\begin{equation}
	a_\star-\log(1+a_\star)=a_\star^2(1-a_\star).
\end{equation}
Consequently, 
\begin{equation}
 	\max_{0<a<1} \left\{\frac{\sqrt{2(1-a^2)}}{a} \bigl(a-\log(1+a)\bigr) \right\}
 	=\frac{\sqrt{2(1-a_\star^2)}}{a_\star} \bigl[a_\star-\log(1+a_\star)\bigr]
 	\triangleq C_\star \label{eq:ach-constant-evaluation}
\end{equation}

Thus, \eqref{eq:ook-achievable-constant} and \eqref{eq:ach-constant-evaluation} give
\begin{equation}
	\liminf_{n\to\infty}\frac{\log M_n}{\sqrt{n\delta}}
	\geq  C_\star \approx 0.2467~\text{nats.} \label{eq:Achievable_Bound}
\end{equation}

As explained in Section~\ref{sub:outline}, the same encoder and decoder with the same number of messages $M_n$ can be used to obtain a lower bound on $C_{\mathrm{pc},\mathrm{F}}(\delta)$ by considering a modified secret key $\tilde{S}_n$. Indeed, if $C_\star$ is $\delta$-achievable under the average error probability constraint then, for every $\delta'>\delta$, $C_\star$ is $\delta'$-achievable under the per-codebook error probability constraint by Lemma~\ref{Lem_Average_Constraint}. It follows that
\begin{equation}
		\liminf_{n\to\infty}
		\frac{\log M_n}{\sqrt{n\delta}}
		\geq C_\star\sqrt{\frac{\delta'}{\delta}}
	\end{equation}
    that is, $C_{\mathrm{pc},\mathrm{F}}(\delta) \geq C_\star\sqrt{\frac{\delta'}{\delta}}$. Since $\delta'$ can be chosen arbitrarily close to $\delta$, we obtain that $C_{\mathrm{pc},\mathrm{F}}(\delta) \geq C_\star$ upon letting $\delta'\to\delta$.

 \subsection{Converse proof}\label{Sec_Converse}  
We next derive a converse under the reverse relative entropy constraint that matches the achievability \eqref{eq:Achievable_Bound}. To this end, we first lower-bound the reverse relative entropy using the Donsker-Varadhan variational formula:

\begin{lemma}[Donsker-Varadhan \cite{DonskerVaradhan1983}]
	\label{lem:variational}
	Let $P,Q$ be probability distributions, and let $G$ be a measurable real-valued function satisfying $\E_P[|G|]<\infty$ and $0<\E_Q[e^G]<\infty$. Then
	\begin{equation}
		\D(P\|Q)\geq \E_P[G]-\log\E_Q[e^G].
		\label{eq:DV}
	\end{equation}
	Equality holds if, and only if, $P\ll Q$ and
	\begin{equation}
		\frac{\mathrm{d}P}{\mathrm{d}Q}
		=\frac{e^G}{\E_Q[e^G]}, \qquad Q\text{-almost surely}. 	\label{eq:DV-equality}
	\end{equation}
\end{lemma}

We apply Lemma~\ref{lem:variational} for the function
\begin{equation}
    G(u^n) = -t T_n^{\mathrm{sc}}(u^n)
\end{equation}
where
\begin{equation}
	T_n^{\mathrm{sc}}(u^n) =\sum_{i=1}^n\psi_{\hat{a}}(u_i).	\label{eq:T}
\end{equation}
and
\begin{equation}
	\psi_{\hat{a}}(u)\triangleq L_{\hat{a}}(u)-1, \quad L_{\hat{a}}(u)\triangleq \frac{q_{\hat{a}}(u)}{q_0(u)}
	=\frac{1}{1+\hat{a}} e^{\hat{a} u/(1+\hat{a})}
	\label{eq:score-def}
\end{equation}
for $u\geq 0$ and some arbitrary, fixed reference energy $\hat{a}$ that is independent of $a_i(m,s)$.

\begin{lemma} \label{lem:score}
	Fix a reference energy $\hat{a}\in(0,1)$. For every message-key pair $(m,s)$, denote $a \triangleq a_i(m,s)$, and let $Q_a$ be the corresponding conditional distribution of $|Y_i|^2$ given $|X_i|^2=a$. The likelihood score then satisfies the following properties:
	\begin{enumerate}
		\item For every transmitted energy $0\leq a<1/\hat{a}$,
		\begin{equation}
			k_{\hat{a}}(a)\triangleq \E_{Q_{a}}\big[\psi_{\hat{a}}(U)\big]
			=\frac{\hat{a} a}{1-\hat{a} a}
			\geq \hat{a} a\geq 0. \label{eq:k}
		\end{equation}
		\item Under no transmission,
		\begin{equation}
			\E_{Q_0}\bigl[\psi_{\hat{a}}(U)\bigr]=0,\qquad
			v_{\hat{a}}\triangleq\E_{Q_0}\bigl[\psi_{\hat{a}}^2(U)\bigr]
			=\frac{\hat{a}^2}{1-\hat{a}^2}<\infty. \label{eq:v}
		\end{equation}
		\item 
		For every $a\geq 0$ and $t\geq 0$,
		\begin{equation}
			\E_{Q_{a}}\big[e^{-t\psi_{\hat{a}}(U)}\big]
			\leq \E_{Q_0}\big[e^{-t\psi_{\hat{a}}(U)}\big]<\infty. \label{eq:coarse}
		\end{equation}
	\end{enumerate}
\end{lemma}
\begin{IEEEproof}
	See Appendix \ref{Appendix_Lem_Score}.
\end{IEEEproof} 
By \eqref{eq:v}, we have
\begin{IEEEeqnarray}{rCl}
	\E_{Q_0}[L_{\hat{a}}(U)] & = & \int_0^\infty q_{\hat{a}}(u)\dd u=1\IEEEeqnarraynumspace \label{eq:E_L}\\
	\E_{Q_0}[|\psi_{\hat{a}}(U)|] & \leq & \E_{Q_0}[L_{\hat{a}}(U)+1]=2\IEEEeqnarraynumspace \label{eq:E_abs_psi}
\end{IEEEeqnarray}
which implies that $\E_{Q_0^{n}}[T_n^{\mathrm{sc}}(U^n)]=0$ and $\E_{Q_0^{ n}}[|T_n^{\mathrm{sc}}(U^n)|]\leq 2n<\infty$. Moreover, \eqref{eq:score-def} gives $\psi_{\hat{a}}(u)\geq -\hat{a}/(1+\hat{a})$ and, hence, for every $t>0$, $0<\E_{Q^n}[e^{-tT_n^{\mathrm{sc}}(U^n)}]<\infty$. Thus, Lemma~\ref{lem:variational} applies with $P=Q_0^{ n}$, $Q=Q^n$, and $G=-tT_n^{\mathrm{sc}}(\cdot)$ and yields the lower bound
\begin{IEEEeqnarray}{lCl}
	\DR& \geq & -t\E_{Q_0^{ n}}[T_n^{\mathrm{sc}}(U^n)]
	-\log\E_{Q^n}\!\left[e^{-tT_n^{\mathrm{sc}}(U^n)}\right]	\nonumber\\
	& = & -\log\E_{Q^n}\!\left[e^{-tT_n^{\mathrm{sc}}(U^n)}\right] 	\IEEEeqnarraynumspace \label{eq:starting}
\end{IEEEeqnarray}
for an arbitrary $t\geq 0$ to be specified later.

To evaluate this exponential moment, define
\begin{equation}
	M_a(t)\triangleq \E_{Q_a}[e^{-t\psi_{\hat{a}}(U)}],
	\quad a\geq 0,\quad t\geq 0. \label{eq:M-setup}
\end{equation}
In particular, $M_a(0)=1$ for every $a\geq 0$. For each fixed message-key pair $(m,s)$, define
	\begin{IEEEeqnarray}{lCl}
		\mathcal{L}_{m,s}(t) & \triangleq & \E_{Q_{x^n(m,s)}}\!\left[e^{-tT_n^{\mathrm{sc}}(U^n)}\right]	\nonumber\\
		& = & \prod_{i=1}^n M_{a_i(m,s)}(t).	\IEEEeqnarraynumspace \label{eq:conditional-Laplace-setup}
	\end{IEEEeqnarray}
	where the equality follows from conditional independence across channel uses given $M=m$ and $S_n=s$. Averaging over both the uniform message and the key then gives
	\begin{IEEEeqnarray}{lCl}
		\E_{Q^n}\!\left[e^{-tT_n^{\mathrm{sc}}(U^n)}\right]
		& = & \E_{M,S_n}[\mathcal{L}_{M,S_n}(t)]\nonumber\\
		& = & \E_{M,S_n}\!\left[\mathcal{L}_{M,S_n}(t) \ind_{\{(M,S_n)\in\mathcal{G}_n\}}\right] 
		+\E_{M,S_n}\!\left[\mathcal{L}_{M,S_n}(t) \ind_{\{(M,S_n)\notin\mathcal{G}_n\}}\right].
		\IEEEeqnarraynumspace\label{eq:complete-mgf_0}
	\end{IEEEeqnarray}
	where $\mathcal{G}_n$ is the set of good message--key pairs defined in \eqref{eq:good-set-definition} below.
	We next construct this set and derive a lower bound on the cost of each good pair, which will be used to bound the two expectations in \eqref{eq:complete-mgf_0}.

	\subsubsection{Good Message-Key Pairs}
	Recall the average error probability constraint \eqref{eq:reliability1}, and choose $\gamma_n\triangleq e^{n^{1/4}}$ and $\eta_n\triangleq\max\{n^{-1},\sqrt{\epsilon_n}\}$, so that $\eta_n\to0$, $\gamma_n\to\infty$, and $\log\gamma_n=o(\sqrt{n})$.
	Define the set of ``good message-key pairs" as
	\begin{equation}
		\mathcal{G}_n\triangleq
		\left\{(m,s)\in\mathcal{M}_n\times\mathcal{S}_n:
		\mathsf{P}_{x^n(m,s)}\bigl(\mathcal{D}_m^{\mathrm{c}}(s)\bigr)\leq\eta_n,
		~\mathsf{P}_0^{ n}\bigl(\mathcal{D}_m(s)\bigr)\leq\gamma_n/M_n \right\}
		\label{eq:good-set-definition}
	\end{equation}
	and its probability by $\rho_n\triangleq\Pr\{(M,S_n)\in\mathcal{G}_n\}$.
	All pairs outside $\mathcal{G}_n$ are considered bad pairs. We next bound the probabilities of violating the two conditions in the definition of $\mathcal{G}_n$. First, Markov's inequality gives
	\begin{IEEEeqnarray}{lCl}
		\IEEEeqnarraymulticol{3}{l}{\Pr\!\left\{
			\mathsf{P}_{x^n(M,S_n)}\bigl(\mathcal{D}_M^{\mathrm{c}}(S_n) \bigr)>\eta_n\right\}}\nonumber\\
		&\leq&\frac{\E_{M,S_n}\!\left[
			\mathsf{P}_{x^n(M,S_n)}\bigl(\mathcal{D}_M^{\mathrm{c}}(S_n) \bigr)\right]}{\eta_n}\nonumber\\
		&\leq&\frac{\epsilon_n}{\eta_n} \nonumber\\
        & \leq & \eta_n
		\IEEEeqnarraynumspace\label{eq:large-error-fraction}
	\end{IEEEeqnarray}
	where the second inequality follows from the average error probability constraint \eqref{eq:reliability1}; and the last inequality follows from $\eta_n\geq\sqrt{\epsilon_n}$.
	Second, for every fixed key $s$, disjointness of Bob's decoding regions implies $\sum_{m=1}^{M_n}\mathsf{P}_0^{ n}(\mathcal{D}_m(s))\leq 1$. Since $M$ is uniform and independent of $S_n$, another application of Markov's inequality yields
	\begin{IEEEeqnarray}{lCl}
		\IEEEeqnarraymulticol{3}{l}{\Pr\!\left\{
			\mathsf{P}_0^{ n}(\mathcal{D}_M(S_n))>\frac{\gamma_n}{M_n}\right\}}\nonumber\\
		&\leq&\frac{M_n}{\gamma_n}\E_{M,S_n}\!\left[
		\mathsf{P}_0^{ n}(\mathcal{D}_M(S_n))\right]\nonumber\\
		&=&\frac{1}{\gamma_n}\E_{S_n}\!\left[\sum_{m=1}^{M_n}
		\mathsf{P}_0^{ n}(\mathcal{D}_m(S_n))\right]\nonumber\\
		&\leq&\frac{1}{\gamma_n}.
		\IEEEeqnarraynumspace\label{eq:large-null-fraction}
	\end{IEEEeqnarray}
	Combining \eqref{eq:large-error-fraction} and \eqref{eq:large-null-fraction} using the union bound gives
	\begin{equation}
		1-\rho_n\leq\eta_n+\gamma_n^{-1}.
	\end{equation}
	Consequently, $\rho_n\to1$ as $n\to\infty$.

\subsubsection{Covertness of Good Message-Key Pairs}
For sufficiently large $n$, $\eta_n\leq 1/2$. For fixed $(m,s)\in\mathcal{G}_n$, define
\begin{equation}
	p\triangleq \mathsf{P}_{x^n(m,s)}(\mathcal{D}_m(s))\geq 1-\eta_n,
	\qquad
	q\triangleq \mathsf{P}_0^{ n}(\mathcal{D}_m(s))
	\leq \frac{\gamma_n}{M_n} \label{eq:q_p}
\end{equation}
where the inequalities follows from the definition of $\mathcal{G}_n$. First, we assume $0<q<1$. Applying the data-processing inequality to the map $y^n\mapsto\ind_{y^n \in\mathcal{D}_m(s)}$ gives
\begin{IEEEeqnarray}{lCl}
	\D(\mathsf{P}_{x^n(m,s)}\|\mathsf{P}_0^{ n})
	& \geq & p\log\frac{p}{q}+(1-p)\log\frac{1-p}{1-q}\nonumber\\
	& \geq & p\log\frac{1}{q}-\Hb(p).\IEEEeqnarraynumspace \label{eq:binary-dp}\\
	& \geq & p\log\frac{M_n}{\gamma_n}	-\Hb(\eta_n)\nonumber\\
	& \geq & (1-\eta_n)\log\frac{M_n}{\gamma_n}	-\Hb(\eta_n)\nonumber\\
	& \triangleq & B_n \IEEEeqnarraynumspace \label{eq:Bn}
\end{IEEEeqnarray}
where $\Hb(p)=-p\log p-(1-p)\log(1-p)$ denotes the binary entropy function.
The third inequality follows because $p\mapsto \Hb(p)$ is increasing on $[0,1/2]$ thus $\Hb(p)=\Hb(1-p)\leq \Hb(\eta_n)$; and also by \eqref{eq:q_p} and \eqref{eq:binary-dp}, for $\log(M_n/\gamma_n)\geq 0$. If $\log(M_n/\gamma_n)<0$, then $B_n<0$, and the same bound follows from nonnegativity of relative entorpy.
Thus,
\begin{equation}
	\D(\mathsf{P}_{x^n(m,s)}\|\mathsf{P}_0^{ n})
	\geq B_n,
	\qquad (m,s)\in\mathcal{G}_n. \label{eq:B}
\end{equation}
We next consider the cases $q=0$ and $q=1$. If $q=0$, then $\mathcal{D}_m(s)$ has Lebesgue measure zero, which implies that $p=0$, contradicting $p\geq 1-\eta_n>0$. Thus $q>0$. Moreover, if $q=1$, \eqref{eq:q_p} implies that $\log \frac{M_n}{\gamma_n}\leq 0$, so $B_n\leq 0$. The inequality \eqref{eq:B} follows then again from the nonnegativity of relative entropy.

To express the relative entropy on the left-hand side of \eqref{eq:B} in terms of the symbol energies, we use that
\begin{equation}
	\log\frac{\mathrm{d}\mathsf{P}_{x^n(m,s)}(y^n)}{\mathrm{d}\mathsf{P}_0^{ n}(y^n)}
	=\sum_{i=1}^n \left[	-\log(1+a_i(m,s))	+\frac{a_i(m,s)}{1+a_i(m,s)}|y_i|^2	\right].
\end{equation}
Further using that $\E[|Y_i|^2\mid M=m,S_n=s]=1+a_i(m,s)$, we obtain
\begin{IEEEeqnarray}{lCl}
	\D(\mathsf{P}_{x^n(m,s)}\|\mathsf{P}_0^{ n})
	& = & \sum_{i=1}^n	\left[-\log(1+a_i(m,s))+\frac{a_i(m,s)}{1+a_i(m,s)}\E[|Y_i|^2\mid M=m,S_n=s]\right]\nonumber\\
	& = & \sum_{i=1}^n	\left[a_i(m,s)-\log(1+a_i(m,s))\right].\IEEEeqnarraynumspace
\end{IEEEeqnarray}
Define the reliability cost by $f(a)\triangleq a-\log(1+a)$ for $a\geq 0$. The lower bound \eqref{eq:B} then implies
\begin{equation}
	\sum_{i=1}^n f(a_i(m,s))\geq B_n,
	\quad (m,s)\in\mathcal{G}_n. \label{eq:good-cost}
\end{equation}
Since $\log M_n\geq 0$, $\gamma_n\geq 1$, $\eta_n\geq 0$, and $\Hb(\eta_n)\leq \log2$, we can further lower-bound $B_n\geq -\log\gamma_n-\log2$.

\subsubsection{Evaluating Score Moments}
The next lemmas compare the expected value of the score $k_{\hat{a}}(\cdot)$ in \eqref{eq:k} with the reliability cost $f(\cdot)$ and with the exponential moment of the likelihood score $\psi_{\hat{a}}(\cdot)$.

\begin{lemma}
	\label{lem:dual}
	Fix a finite interval endpoint $\bar{a}>1$ and a reference energy $\hat{a}\in[\hat{a}_{\mathrm c},1)$, where
	$\hat{a}_{\mathrm c}\triangleq 2\log2-1$. Let
	\begin{equation}
		\lambda(\hat{a})
		\triangleq \sup_{0<a\leq 1} \frac{f(a)}{k_{\hat{a}}(a)}.
		\label{eq:lambda-general}
	\end{equation}
	Then, there exists a fixed $L\in(1,1/\hat{a})$, depending	only on $(\bar{a},\hat{a})$, such that
	\begin{equation}
		f(a)\leq \lambda(\hat{a})	k_{\hat{a}}\bigl(\min\{a,L\}\bigr),
		\qquad 0\leq a\leq \bar{a}. \label{eq:capped-majorant}
	\end{equation}
	\end{lemma}
	\begin{IEEEproof}
See Appendix \ref{Appendix_Lem_Dual}.
\end{IEEEproof} 
Observe that $\lambda(\hat{a})$ depends only on the reference energy $\hat{a}$ and is independent of the actual energy $a$ and the interval endpoint $\bar{a}$.

\begin{lemma} 
\label{lem:mgf}
Fix $\hat{a}\in(0,1)$, $L\in (0,1/\hat{a})$, and
\begin{equation}
	{1<r<\min\left\{2,\frac{1+\hat{a}}{(1+L)\hat{a}}\right\}.} \label{eq:r}
\end{equation}
Then, there exist constants {$C(\hat{a},L,r)<\infty$ and
	$t_0(\hat{a},L,r)>0$}, depending only on $\hat{a},L,r$ but not on $a$, such that
\begin{equation}
	\log M_{a}(t)\leq \log M_0(t)
	-\left(t-{C(\hat{a},L,r)}t^r \right)k_{\hat{a}}(a),\qquad 0<t\leq {t_0(\hat{a},L,r)}, \quad a\in [0,L].
	\label{eq:uniform-mgf}
\end{equation}
Moreover,
\begin{equation}
	\log M_0(t)=\frac{v_{\hat{a}}t^2}{2}+o(t^2),\qquad t\downarrow0. \label{eq:null-expansion}
\end{equation}
\end{lemma}
\begin{IEEEproof}
See Appendix \ref{Appendix_Lem_MGF}.
\end{IEEEproof}

By Lemma \ref{lem:mgf}, if $a_i(m,s)\leq L$ for every $i$, then
\begin{IEEEeqnarray}{lCl}
\log\frac{M_0^n(t)}{\mathcal{L}_{m,s}(t)} & = & \sum_{i=1}^n\log\frac{M_0(t)}{M_{a_i(m,s)}(t)} \nonumber\\
& \geq & \bigl(t-C(\hat{a},L,r)t^r\bigr) \sum_{i=1}^n k_{\hat{a}}(a_i(m,s))\IEEEeqnarraynumspace
\end{IEEEeqnarray}
with $0<t\leq t_0(\hat{a},L,r)$.

\subsubsection{Control the Negative Moment Generating Function}
Fix $\hat{a}\in[\hat{a}_{\mathrm{c}},1)$ and a finite $\bar{a}>1/\hat{a}$, and choose $L$ as in Lemma~\ref{lem:dual}. These parameters are independent of $n$, the message $m$, and the key $s$.
To control the negative moment generating function $M_a(\cdot)$ uniformly over all possible symbol energies, we divide the analysis into three ranges: $[0,\bar{a}],~(\bar{a},b_n],~(b_n,\infty)$, where $b_n=\log^2 n$ and, hence, $\bar{a}<b_n$ for all sufficiently large $n$. The main ideas of proofs are as follows:
\begin{enumerate}
\item $0\leq  a\leq  \bar{a}$: The upper bound presented in Lemma~\ref{lem:mgf}, combined with the cost comparison in Lemma~\ref{lem:dual}, yields an upper bound on $M_a(\cdot)$ in terms of $f(a)$.
\item $\bar{a}<a\leq  b_n$: An estimate of the tail probability together with the monotonicity of $a\mapsto M_a(\cdot)$ allows us to extend the same cost-dependent upper bound to this range.
\item $a>b_n$: A direct large-energy estimate yields a uniformly-vanishing upper bound on $M_a(\cdot)$.
\end{enumerate}

Before we proceed to bound $M_a(\cdot)$, we introduce some notation, which we will use throughout the proofs. Define $d_L(t)\triangleq t-C(\hat{a},L,r)t^r$. Since \eqref{eq:uniform-mgf} in Lemma~\ref{lem:mgf} holds for all $0<t\leq t_0(\hat{a},L,r)$, we can assume without loss of generality that $C(\hat{a},L,r)t_0(\hat{a},L,r)^{r-1}\leq 1/2$. Hence, for  $0<t\leq  t_0(\hat{a},L,r)$,
\begin{equation}
\frac{t}{2}\leq  d_L(t)\leq t.
\end{equation}
Let
\begin{equation}
t_n=\sqrt{\frac{2\delta}{nv_{\hat{a}}}}
\quad \text{and}
\quad b_n=\log^2 n.
\label{eq:tn}  
\end{equation}
Since $t_n\to0$ and $b_n\to\infty$ as $n\to \infty$, we have for all sufficiently large $n$,
\begin{equation}
0<t_n\leq  t_0(\hat{a},L,r)\leq 1,
\quad
\frac{t_n}{2}\leq d_L(t_n)\leq  t_n,
\quad \bar{a}<b_n.
\end{equation}

We are now ready to bound $M_a(\cdot)$ for the three different ranges:

\subsubsection*{$0\leq a \leq \bar{a}$}
Fix $a\in[0,\bar{a}]$ and $0<t\leq  t_0(\hat{a},L,r)$,	and let $\gamma= \min\{a,L\}$. Further let $U_0\sim\operatorname{Exp}(1)$. Since $u\mapsto\psi_{\hat{a}}(u)$ is increasing and $\gamma\leq  a$,
\begin{IEEEeqnarray}{lCl}
	M_a(t) & = & \E\left[e^{-t\psi_{\hat{a}}((1+a)U_0)}\right]\nonumber\\
	& \leq & \E\left[e^{-t\psi_{\hat{a}}((1+\gamma)U_0)}\right] \nonumber\\
	& = & M_\gamma(t).\IEEEeqnarraynumspace
\end{IEEEeqnarray}
Because $\gamma\in[0,L]$, we can apply Lemma~\ref{lem:mgf} to obtain
\begin{IEEEeqnarray}{lCl}
	\log M_a(t) & \leq & \log M_\gamma(t)\nonumber\\
	& \leq & \log M_0(t)-d_L(t)k_{\hat{a}}(\gamma)  \nonumber \\
	& \leq & \log M_0(t)-\frac{d_L(t)}{\lambda(\hat{a})}f(a),
	\qquad 0\leq  a\leq  \bar{a},	\IEEEeqnarraynumspace \label{eq:pointwise-good-mgf}
\end{IEEEeqnarray}
where the last inequality is by Lemma~\ref{lem:dual}. Taking $t=t_n$ yields
\begin{equation}
	\log M_a(t_n) \leq \log M_0(t_n) - \frac{d_L(t_n)}{\lambda(\hat{a})}f(a),
	\quad 0\leq  a\leq  \bar{a}. \label{eq:MGF_UB1}
\end{equation}

\subsubsection*{$a\in(\bar{a},b_n]$}
Since $u\mapsto\psi_{\hat{a}}(u)$ and $a\mapsto f(a)$ are increasing, we have $M_a(t_n)\leq M_{\bar{a}}(t_n)$ and $f(a)\leq f(b_n)$. Let
\begin{equation}
\label{eq:beta_ahat_def}
	\beta_{\hat{a}}\triangleq \frac{\hat{a}}{1+\hat{a}},
	\qquad
	\alpha\triangleq \frac{1}{\beta_{\hat{a}}(1+\bar{a})}.
\end{equation}
Since $\bar{a}>1/\hat{a}$, we have
\begin{equation}
	\beta_{\hat{a}}(1+\bar{a})
	>\frac{\hat{a}}{1+\hat{a}}\left(1+\frac{1}{\hat{a}}\right)=1
\end{equation}
so $0<\alpha<1$. For $U\sim Q_{\bar{a}}$, define $\pi_n\triangleq Q_{\bar{a}}\{t_n\psi_{\hat{a}}(U)\geq 1\}$. Substituting \eqref{eq:score-def} into this probability gives
\begin{IEEEeqnarray}{lCl}
	\pi_n & = & Q_{\bar{a}}\left\{
	\frac{t_n}{1+\hat{a}}e^{\beta_{\hat{a}}U}-t_n\geq 1
	\right\}\nonumber\\
	& = & Q_{\bar{a}}\left\{
	U\geq \frac{1}{\beta_{\hat{a}}}
	\log\bigl((1+\hat{a})(1+t_n^{-1})\bigr)
	\right\}\nonumber\\
	& = & \bigl((1+\hat{a})(1+t_n^{-1})\bigr)^{-\alpha}\nonumber\\
	& \geq & \bigl(2(1+\hat{a})\bigr)^{-\alpha}t_n^\alpha
	\IEEEeqnarraynumspace \label{eq:threshold-tail-at-am}
\end{IEEEeqnarray}
where the third equality follows because $Q_{\bar{a}}(U\geq  u)=e^{-u/(1+\bar{a})}$ for $u\geq 0$; the last inequality follows because $1+t_n^{-1}\leq 2t_n^{-1}$ for $0<t_n\leq 1$ and $0<\alpha<1$.

For $u\geq 0$, the score satisfies $\psi_{\hat{a}}(u)\geq \psi_{\hat{a}}(0)=-\beta_{\hat{a}}$. Therefore,
\begin{IEEEeqnarray*}{rCl}
	e^{-t_n\psi_{\hat{a}}(u)}
	& \leq &
	\begin{cases}
		e^{-1}, & t_n\psi_{\hat{a}}(u)\geq 1,\\
		e^{\beta_{\hat{a}}t_n}, & t_n\psi_{\hat{a}}(u)<1
	\end{cases}
\end{IEEEeqnarray*}
and we can upper-bound $M_{\bar{a}}(t_n)$ as
\begin{IEEEeqnarray}{lCl}
	M_{\bar{a}}(t_n) & = & \E_{Q_{\bar{a}}}\!\left[e^{-t_n\psi_{\hat{a}}(U)}\ind_{\{t_n\psi_{\hat{a}}(U)\geq 1\}}\right]
	+\E_{Q_{\bar{a}}}\!\left[e^{-t_n\psi_{\hat{a}}(U)}\ind_{\{t_n\psi_{\hat{a}}(U)<1\}}\right]\nonumber\\
	& \leq & e^{-1}\pi_n+e^{\beta_{\hat{a}}t_n}(1-\pi_n)\nonumber\\
	& = & e^{\beta_{\hat{a}}t_n}	\bigl[1-(1-e^{-1-\beta_{\hat{a}}t_n})\pi_n\bigr]\nonumber\\
	& \leq & e^{\beta_{\hat{a}}t_n}	\bigl[1-(1-e^{-1})\pi_n\bigr] \IEEEeqnarraynumspace \label{eq:threshold-mgf-at-am}
\end{IEEEeqnarray}
where the last inequality follows because $e^{-1-\beta_{\hat{a}}t_n}\leq e^{-1}$. Furthermore, since $\E_{Q_0}[\psi_{\hat{a}}(U)]=0$, Jensen's inequality yields that
\begin{equation}
	M_0(t_n) \geq \exp\!\left(-t_n\E_{Q_0}[\psi_{\hat{a}}(U)]\right)=1. \label{eq:M0_LB}
\end{equation}
Combining \eqref{eq:threshold-mgf-at-am} and \eqref{eq:M0_LB} then given gives
\begin{IEEEeqnarray}{lCl}
	\log M_{\bar{a}}(t_n) & \leq & \log M_0(t_n) +\beta_{\hat{a}}t_n
	+\log\bigl(1-(1-e^{-1})\pi_n\bigr)\nonumber\\
	& \leq & \log M_0(t_n) + \beta_{\hat{a}}t_n - (1-e^{-1})\pi_n\nonumber\\
	& \leq & \log M_0(t_n) + \beta_{\hat{a}}t_n - (1-e^{-1})(2(1+\hat{a}))^{-\alpha}t_n^\alpha
\end{IEEEeqnarray}
where the second inequality follows from the inequality $\log(1-x)\leq x$ for $0<x<1$, and the last inequality follows from~\eqref{eq:threshold-tail-at-am}.

Denote $c_{\bar{a}}\triangleq\tfrac{1}{2}(1-e^{-1})(2(1+\hat{a}))^{-\alpha}>0$. Note that $\alpha$ and $c_{\bar{a}}$ both depend only on the fixed parameters $(\hat{a},\bar{a})$. Since $t_n^{1-\alpha}\to0$ as $n\to\infty$, we have for sufficiently large $n$
\begin{IEEEeqnarray}{lCl}
	\log M_{\bar{a}}(t_n) & \leq & \log M_0(t_n) - t_n^{\alpha}\left(2 c_{\bar{a}}- \beta_{\hat{a}}t_n^{1-\alpha}\right) \nonumber\\ 
    & \leq & \log M_0(t_n) - t_n^{\alpha} c_{\bar{a}}.
	\label{eq:threshold-loss-at-am}
\end{IEEEeqnarray}
Using that $d_L(t_n)\leq  t_n$ and $f(b_n)\leq b_n$, we obtain
\begin{IEEEeqnarray}{lCl}
	\frac{d_L(t_n)f(b_n)}{\lambda(\hat{a}) c_{\bar{a}}t_n^\alpha} & \leq & \frac{t_n^{1-\alpha}b_n}{\lambda(\hat{a}) c_{\bar{a}}}
	\nonumber\\
	& = & \frac{(2\delta/v_{\hat{a}})^{(1-\alpha)/2}}
	{\lambda(\hat{a}) c_{\bar{a}}}
	\frac{(\log n)^2}{n^{(1-\alpha)/2}}\IEEEeqnarraynumspace
\end{IEEEeqnarray}
which tends to 0 as $n\to \infty$. We thus have for sufficiently large $n$
\begin{equation}
	c_{\bar{a}}t_n^\alpha
	\geq \frac{d_L(t_n)}{\lambda(\hat{a})}f(b_n)
	\geq \frac{d_L(t_n)}{\lambda(\hat{a})}f(a), \quad \bar{a} < a \leq b_n
	\label{eq:threshold-intermediate}
\end{equation}
where the second inequality follows from the monotonicity of $f(\cdot)$. Further using that $M_a(t_n) \leq M_{\bar{a}}(t_n)$, we obtain from  \eqref{eq:threshold-loss-at-am} and \eqref{eq:threshold-intermediate} that
\begin{equation}
	\log M_a(t_n)
	\leq \log M_0(t_n)-\frac{d_L(t_n)}{\lambda(\hat{a})}f(a),
	\qquad \bar{a} \leq a\leq b_n.
	\label{eq:threshold-pointwise2}
\end{equation}

\subsubsection*{$a>b_n$}
For every $a\geq 0$, the density $q_a$ satisfies $q_a(u)\leq (1+a)^{-1}$ for $u\geq 0$. Hence,
\begin{IEEEeqnarray}{lCl}
	M_a(t) & = & e^t\int_0^\infty q_a(u) \exp\left(-\frac{t e^{\beta_{\hat{a}}u}}{1+\hat{a}}\right) \dd u\nonumber\\
	& \leq & \frac{e^t}{1+a} \int_0^\infty \exp\left(-\frac{t e^{\beta_{\hat{a}}u}}{1+\hat{a}}\right) \dd u.
	\IEEEeqnarraynumspace \label{eq:threshold-mgf-density}
\end{IEEEeqnarray}
For $0<t\leq 1$, let
\begin{equation}
	u_t\triangleq \frac{1}{\beta_{\hat{a}}}\log\frac{1+\hat{a}}{t}>0.
\end{equation}
Then, splitting the integral at $u_t$ yields
\begin{IEEEeqnarray}{lCl}
	\int_0^\infty \exp\!\left(-\frac{t e^{\beta_{\hat{a}}u}}{1+\hat{a}}\right)\dd u
	\quad & = & \int_0^{u_t}
	\exp\!\left(-\frac{t e^{\beta_{\hat{a}}u}}{1+\hat{a}}\right)\dd u
	+\int_{u_t}^\infty
	\exp\!\left(-\frac{t e^{\beta_{\hat a}u}}{1+\hat a}\right)\dd u \nonumber\\
	& \leq & u_t+\frac{1}{\beta_{\hat{a}}}\int_1^\infty\frac{e^{-w}}{w}\dd w \nonumber\\
	& \leq & \frac{1}{\beta_{\hat{a}}}	\left(\log\frac{1+\hat{a}}{t}+e^{-1}\right) \IEEEeqnarraynumspace \label{eq:Mat_exp}
\end{IEEEeqnarray}
where the first inequality follows because, for $[0,u_t]$,
\begin{equation}
	0<\exp\left(-\frac{t e^{\beta_{\hat{a}}u}}{1+\hat{a}}\right)\leq 1.
\end{equation}
and from the change of variable from $u$ to $w=t e^{\beta_{\hat{a}}u}/(1+\hat{a})$; The second inequality by bounding the integral as
\begin{equation}
	\int_1^\infty\frac{e^{-w}}{w}\dd w \leq \int_1^\infty e^{-w}\dd w=e^{-1}.
\end{equation}
 
Substituting \eqref{eq:Mat_exp} into \eqref{eq:threshold-mgf-density} yields
\begin{equation}
	M_a(t)	\leq \frac{e^t}{\beta_{\hat{a}}(1+a)} \left(\log\frac{1+\hat{a}}{t}+e^{-1}\right),
	\qquad 0<t\leq 1. \label{eq:threshold-mgf-logt}
\end{equation}
At $t=t_n=\sqrt{\frac{2\delta}{nv_{\hat{a}}}}$, we have
\begin{equation}
	\log\frac{1+\hat{a}}{t_n}+e^{-1}
	=\frac{1}{2}\log n+\log\left((1+\hat{a})\sqrt{\frac{v_{\hat{a}}}{2\delta}}\right)+e^{-1}.
\end{equation}
Let
\begin{equation}
	K_{\mathrm{tail}}\triangleq 
	\frac{e}{\beta_{\hat{a}}}\left(\frac{1}{2}+\left|\log\left((1+\hat{a})\sqrt{\frac{v_{\hat{a}}}{2\delta}}\right)+e^{-1}\right|\right).
\end{equation}
Further note that, for sufficiently large $n$, we have that $t_n\leq 1$ and $\log n\geq 1$. It thus follows from \eqref{eq:threshold-mgf-logt} that, for every $a>b_n$,
\begin{IEEEeqnarray}{lCl}
	M_a(t_n) & \leq & \frac{e^{t_n}}{\beta_{\hat{a}}(1+a)}
	\left(\frac{1}{2}\log n+\log\left((1+\hat{a})\sqrt{\frac{v_{\hat{a}}}{2\delta}}\right)+e^{-1}\right)\nonumber\\
	& \leq & \frac{e}{\beta_{\hat{a}}(1+a)}
	\left(\frac{1}{2}+\left|\log\left((1+\hat{a})\sqrt{\frac{v_{\hat{a}}}{2\delta}}\right)+e^{-1}\right|\right)\log n\nonumber\\
	& = & \frac{K_{\mathrm{tail}}\log n}{1+a}\nonumber\\
	& \leq & \frac{K_{\mathrm{tail}}\log n}{1+b_n}.
	\IEEEeqnarraynumspace \label{eq:threshold-high}
\end{IEEEeqnarray}
The second inequality uses $e^{t_n}\leq e$ and $\frac{1}{2}\log n+A\leq(\frac{1}{2}+|A|)\log n$
for $\log n\geq1$.
Using that $b_n=\log^2 n$ and $M_0(t_n)\geq 1$, and defining
\begin{equation}
\kappa_n \triangleq \frac{K_{\mathrm{tail}}\log n}{1+\log^2 n} 
\end{equation}
we thus obtain the bound
\begin{equation}
M_a(t_n) \leq \kappa_n M_0(t_n)\label{eq:Ma_M0_Bound}
\end{equation}
uniformly for all energies $a>b_n$.

Combining \eqref{eq:MGF_UB1}, \eqref{eq:threshold-pointwise2}, and \eqref{eq:Ma_M0_Bound}, we obtain that
\begin{equation}
\frac{M_{a_i(m,s)}(t_n)}{M_0(t_n)}\leq
\begin{cases}
	\exp\!\left(-\dfrac{d_L(t_n)}{\lambda(\hat{a})}f(a_i(m,s))\right),
	&0\leq a_i(m,s)\leq b_n,\\[3pt]
	\kappa_n,&a_i(m,s)>b_n.
\end{cases}
\label{eq:coordinate-mgf-two-ranges}
\end{equation}
Thus, if $(m,s)\in\mathcal{G}_n$ and $a_i(m,s)\leq b_n$ for all $i\in\{1,\ldots,n\}$, \eqref{eq:conditional-Laplace-setup} and \eqref{eq:coordinate-mgf-two-ranges} give
\begin{IEEEeqnarray}{lCl}
\frac{\mathcal{L}_{m,s}(t_n)}{M_0(t_n)^n} & = & \prod_{i=1}^n	\frac{M_{a_i(m,s)}(t_n)}{M_0(t_n)}\nonumber\\
& \leq & \exp\left(-\frac{d_L(t_n)}{\lambda(\hat{a})}\sum_{i=1}^n f(a_i(m,s))\right)\nonumber\\
& \leq & \exp\left(-\frac{d_L(t_n)B_n}{\lambda(\hat{a})}\right)\IEEEeqnarraynumspace \label{eq:L_M0_1}
\end{IEEEeqnarray}
where the last inequality follows from \eqref{eq:good-cost}.
If $a_j(m,s)>b_n$ for some $j\in\{1,\ldots,n\}$, then \eqref{eq:coordinate-mgf-two-ranges} gives
\begin{equation}
\frac{\mathcal{L}_{m,s}(t_n)}{M_0(t_n)^n}
=  \frac{M_{a_j(m,s)}(t_n)}{M_0(t_n)} \prod_{i\ne j}\frac{M_{a_i(m,s)}(t_n)}{M_0(t_n)}
\leq  \kappa_n \label{eq:L_M0_2}
\end{equation}
where the inequality follows because $M_a(t_n)\leq M_0(t_n)$ (Lemma~\ref{lem:score}).

Combining \eqref{eq:L_M0_1} and \eqref{eq:L_M0_2}  yields, for every good message-key pair,
\begin{equation}
\mathcal{L}_{m,s}(t_n)
\leq M_0(t_n)^n	\max\left\{\exp\left(-\frac{d_L(t_n)B_n}{\lambda(\hat{a})}\right), \kappa_n\right\},
\quad (m,s)\in\mathcal{G}_n. \label{eq:good-Laplace}
\end{equation}
If $(m,s)\notin\mathcal{G}_n$, we use again $M_{a}(t_n)\leq M_0(t_n)$ to upper-bound
\begin{equation}
\mathcal{L}_{m,s}(t_n) \leq M_0^n(t_n),
\quad (m,s)\notin\mathcal{G}_n,\quad t\geq 0.	\label{eq:bad-Laplace}
\end{equation}
Note that the final bounds on $\mathcal{L}_{m,s}(t_n)$ do not depend on the values of $a^n(m,s)$ and even allow these values to grow with the blocklength.

\subsubsection{Average Over Messages and Secret Key}
Using \eqref{eq:converse-key-mixture}, \eqref{eq:conditional-Laplace-setup}, \eqref{eq:good-Laplace}, and \eqref{eq:bad-Laplace} at $t=t_n$, we obtain for sufficiently large $n$
\begin{IEEEeqnarray}{lCl}
	\IEEEeqnarraymulticol{3}{l}{\E_{Q^n}\big[e^{-t_n\sum_{i=1}^n\psi_{\hat{a}}(U^n)}\big]}\nonumber\\
	\quad &=&\E_{M,S_n}\!\left[\mathcal{L}_{M,S_n}(t_n)\ind_{\{(M,S_n)\in\mathcal{G}_n\}}\right]
	+\E_{M,S_n}\!\left[\mathcal{L}_{M,S_n}(t_n) \ind_{\{(M,S_n)\notin\mathcal{G}_n\}}\right]\nonumber\\
	&\leq&\rho_n M_0^n(t_n)\max\{e^{-d_L(t_n)B_n/\lambda(\hat{a})},\kappa_n\}
	+(1-\rho_n)M_0^n(t_n)\nonumber\\
	&=&M_0^n(t_n)\bigl(\rho_n\max\{e^{-d_L(t_n)B_n/\lambda(\hat{a})},\kappa_n\}
	+(1-\rho_n)\bigr).
	\IEEEeqnarraynumspace\label{eq:complete-mgf}
\end{IEEEeqnarray}
Substituting \eqref{eq:complete-mgf} into \eqref{eq:starting} yields
\begin{IEEEeqnarray}{lCl}
    \DR
    & \geq & -\log \left(M_0^n(t_n)\bigl(\rho_n\max\{e^{-d_L(t_n)B_n/\lambda(\hat{a})},\kappa_n\}
    +(1-\rho_n)\bigr)\right)\nonumber\\
    & = & -n\log M_0(t_n)
    -\log \bigl(\rho_n\max\{e^{-d_L(t_n)B_n/\lambda(\hat{a})},\kappa_n\}
    +(1-\rho_n)\bigr).	\IEEEeqnarraynumspace \label{eq:master}
\end{IEEEeqnarray}

\subsubsection{Upper bound on $B_n$}
Using \eqref{eq:null-expansion} in Lemma~\ref{lem:mgf}, together with our choice $t_n=\sqrt{\frac{2\delta}{nv_{\hat{a}}}}$, we obtain that
\begin{IEEEeqnarray}{lCl}
n\log M_0(t_n) & = & \frac{nv_{\hat{a}}t_n^2}{2}+n\,o(t_n^2)\nonumber\\
& = & \delta+o(1). \IEEEeqnarraynumspace \label{eq:An-limit}
\end{IEEEeqnarray}
Rearranging \eqref{eq:master}, and applying the covertness constraint $\DR \leq \delta$, we obtain that
\begin{equation}
e^{-\delta-n\log M_0(t_n)} - (1-\rho_n)
\leq \rho_n\max\left\{e^{-d_L(t_n)B_n/\lambda(\hat{a})},\kappa_n\right\}.
\label{eq:direct-inversion-first}
\end{equation}
Next define
\begin{equation}
R_n\triangleq \frac{e^{-\delta-n\log M_0(t_n)}-(1-\rho_n)}{\rho_n}.
\label{eq:threshold-required-mgf}
\end{equation}
By \eqref{eq:direct-inversion-first}, we have that
\begin{equation}
R_n\leq \max\left\{e^{-d_L(t_n)B_n/\lambda(\hat{a})},\kappa_n\right\}.
\end{equation}
Furthermore, since $\rho_n \to 1$ and $n \log M_0(t_n) \to \delta$ as $n\to\infty$ (cf.~\eqref{eq:An-limit}), it follows that $R_n\to e^{-2\delta}>0$. We next note that $\kappa_n\to0$, so $\kappa_n<R_n$ for sufficiently large $n$ and, hence, $R_n\leq e^{-d_L(t_n)B_n/\lambda(\hat{a})}$. Consequently, 
\begin{IEEEeqnarray}{lCl}
B_n & \leq & -\frac{\lambda(\hat{a})}{d_L(t_n)}\log R_n\nonumber\\
& = & \frac{\lambda(\hat{a})}{d_L(t_n)} \log\frac{\rho_n}{e^{-\delta-n\log M_0(t_n)}-(1-\rho_n)}.
\IEEEeqnarraynumspace \label{eq:direct-B-bound}
\end{IEEEeqnarray}
By the continuity of the logarithm function,
\begin{equation}
\log\frac{\rho_n}{e^{-\delta-n\log M_0(t_n)}-(1-\rho_n)}
=2\delta+o(1). \label{eq:bad-inversion-correction}
\end{equation}
Dividing \eqref{eq:direct-B-bound} by $\sqrt{n}$, we then obtain that
\begin{IEEEeqnarray}{lCl}
\limsup_{n\to\infty}\frac{B_n}{\sqrt{n}} & \leq & \lim_{n\to\infty}\frac{\lambda(\hat{a})(-\log R_n)}{\sqrt{n}\,d_L(t_n)} \nonumber\\
& = & \frac{2\lambda(\hat{a})\delta}{\sqrt{2\delta/v_{\hat{a}}}} \nonumber\\
& = & \lambda(\hat{a})\sqrt{2\delta\,v_{\hat{a}}} \IEEEeqnarraynumspace \label{eq:B-direct-limit}
\end{IEEEeqnarray}
where the second step follows because
\begin{IEEEeqnarray}{lCl}
\sqrt{n} d_L(t_n) & = & \sqrt{n}\,t_n	\left(1-C(\hat{a},L,r)t_n^{r-1}\right)\nonumber\\
& = & \sqrt{\frac{2\delta}{v_{\hat{a}}}}	\left(1-C(\hat{a},L,r)t_n^{r-1}\right)	\IEEEeqnarraynumspace \label{eq:dn-limit}
\end{IEEEeqnarray}
which implies $\sqrt{n} d_L(t_n)\to \sqrt{\frac{2\delta}{v_{\hat{a}}}}$, since $r>1$ and $t_n\to0$ as $n\to\infty$.

By the definition of $B_n$ in \eqref{eq:Bn}, 
\begin{equation}
\frac{\log M_n}{\sqrt{n}}
=\frac{\log\gamma_n}{\sqrt{n}} + \frac{B_n/\sqrt{n}+\Hb(\eta_n)/\sqrt{n}}{1-\eta_n}.
\label{eq:message-from-B}
\end{equation}
Recall that $\eta_n\to0$, $\log\gamma_n=o(\sqrt{n})$, and $0\leq \Hb(\eta_n)\leq \log2$. Combining \eqref{eq:message-from-B} with \eqref{eq:B-direct-limit}, we obtain for every $\hat{a}\in[\hat{a}_{\mathrm{c}},1)$ (where $\hat{a} \triangleq 2\log 2 - 1$ as in Lemma~\ref{lem:dual})
\begin{equation}
\liminf_{n\to\infty}\frac{\log M_n}{\sqrt{n\delta}}
\leq \sqrt{2v_{\hat{a}}}\,\lambda(\hat{a}). \label{eq:general-reference-bound}
\end{equation}

\subsubsection{Evaluation of $\lambda(\hat{a})$}
Fix $\hat{a}\in[\hat{a}_{\mathrm{c}},1)$, and choose some $\bar{a}>1/\hat{a}$ and $L\in(1,1/\hat{a})$. For each $\hat{a}$, these auxiliary parameters are chosen independently of $n$. Recall the definition of $\lambda(\hat{a})$ in \eqref{eq:lambda-general}. In particular, $\lambda(\hat{a})$ is independent of $a$ and $\bar{a}$.

We next define
\begin{equation}
F(\hat{a},a)
\triangleq \sqrt{2v_{\hat{a}}}\frac{f(a)}{k_{\hat{a}}(a)}
=\frac{\sqrt{2}f(a)}{a} \frac{1-\hat{a} a}{\sqrt{1-\hat{a}^2}},
\quad 0<a\leq 1\label{eq:step9-F}
\end{equation}
where the second equation is by \eqref{eq:k} and \eqref{eq:v}. It follows from \eqref{eq:general-reference-bound} that, for every fixed $\hat{a}\in[\hat{a}_{\mathrm{c}},1)$,
\begin{IEEEeqnarray}{lCl}
\liminf_{n\to\infty}\frac{\log M_n}{\sqrt{n\delta}}
& \leq &  \sqrt{2v_{\hat{a}}}\,\lambda(\hat{a})\nonumber\\
& = &  \sup_{0<a\leq 1}F(\hat{a},a).
\IEEEeqnarraynumspace \label{eq:step9-minimax}
\end{IEEEeqnarray}
To solve the optimization of $F(\hat{a},a)$ over $a$, we calculate the derivative as
\begin{IEEEeqnarray}{lCl}
\frac{\partial F(\hat{a},a)}{\partial a} 
& = & \frac{\sqrt{2}}{\sqrt{1-\hat{a}^2}}\left[\left(\frac{1}{a}-\hat{a}\right)f'(a)-\frac{f(a)}{a^2}\right]\nonumber\\
& = & \frac{\sqrt{2}}{\sqrt{1-\hat{a}^2}}\frac{a}{(1+a)}\left(T(a)-\hat{a}\right),
\IEEEeqnarraynumspace \label{eq:ratio-derivative-step9}
\end{IEEEeqnarray}
where
\begin{equation}
\label{eq:ratio-derivative-aux}
T(a)\triangleq \frac{(1+a)\log(1+a)-a}{a^3}.
\end{equation}
It can be showed that $a\mapsto T(a)$ is continuously differentiable and strictly decreasing	on $(0,1]$. Moreover,
\begin{equation}
\lim_{a\downarrow0}T(a)=\infty,
\qquad T(1)=2\log2-1\triangleq \hat{a}_{\mathrm{c}}.
\end{equation}
Consequently, for every $\hat{a}\in[\hat{a}_{\mathrm{c}},1)$, there is a unique $a_{\hat{a}}\in(0,1]$ satisfying $T(a_{\hat{a}})=\hat{a}$ by the intermediate value theorem. In particular, $a_{\hat{a}}=1$ when $\hat{a}=\hat{a}_{\mathrm{c}}$, and $a_{\hat{a}}\in(0,1)$ when $\hat{a}>\hat{a}_{\mathrm{c}}$. Furthermore, $a\mapsto F(\hat{a},a)$ is strictly increasing for $0<a<a_{\hat{a}}$ and strictly decreasing for $a_{\hat{a}}<a\leq 1$. Therefore,
\begin{equation}
\sup_{0<a\leq 1}F(\hat{a},a)
=F(\hat{a},a_{\hat{a}}). \label{eq:step9-inner-value}
\end{equation}
and the right-hand side of \eqref{eq:step9-minimax} becomes
\begin{equation}
\liminf_{n\to\infty}\frac{\log M_n}{\sqrt{n\delta}}
\leq \sqrt{2}\,\frac{f(a_{\hat{a}})}{a_{\hat{a}}} \frac{1-\hat{a} a_{\hat{a}}}{\sqrt{1-\hat{a}^2}}. \label{eq:Inf_F}
\end{equation}
Since $\hat{a}\in(\hat{a}_{\mathrm{c}},1)$ was arbitrary, any choice of $\hat{a}$ yields an upper bound. In particular, we will choose $\hat{a}$ as the solution to $T(\hat{a})=\hat{a}$. Since $a\mapsto T(a)$ is continuous and strictly decreasing, $T(a)-a$ is also continuous and strictly decreasing. Moreover,
\begin{IEEEeqnarray}{rClCl}
T(1/2)-1/2 & \approx & 0.3656 & > & 0,\nonumber\\
T(1)-1 & = & \hat{a}_{\mathrm{c}}-1 & < & 0.\IEEEeqnarraynumspace
\end{IEEEeqnarray}
It follows that there is a unique $a_{\star}$ satisfying $T(a_\star)=a_\star$. Furthermore, by uniqueness, $a_{a_\star}=a_\star$. Thus, $\hat{a}=a_{\hat{a}}=a_{\star}$ and the upper bound \eqref{eq:Inf_F} becomes
\begin{equation}
\liminf_{n\to\infty}\frac{\log M_n}{\sqrt{n\delta}}
\leq \sqrt{2}\,\frac{f(a_{\star})}{a_{\star}} \frac{1-a_{\star}^2}{\sqrt{1-a_{\star}^2}}. \label{eq:UB_astar}
\end{equation}
The right-hand side of \eqref{eq:UB_astar} can be simplified as follows. The defining equation $T(a_\star)=a_\star$ gives
\begin{equation}
(1+a_\star)\log(1+a_\star)-a_\star=a_\star^4.
\end{equation}
Hence
\begin{IEEEeqnarray}{lCl}
f(a_\star) & = & a_\star-\log(1+a_\star)\nonumber\\
& = & a_\star-\frac{a_\star+a_\star^4}{1+a_\star}\nonumber\\
& = & a_\star^2(1-a_\star).
\IEEEeqnarraynumspace \label{eq:step9-astar}
\end{IEEEeqnarray}
The upper bound \eqref{eq:UB_astar} can thus be written as 
\begin{equation}
\liminf_{n\to\infty}\frac{\log M_n}{\sqrt{n\delta}}\leq \sqrt{2}\,a_\star(1-a_\star)\sqrt{1-a_\star^2} =C_\star. \label{eq:Converse_Bound}
\end{equation}
By numerically solving $T(a_\star)=a_\star$, we obtain the approximate solutions $a_\star\approx0.6462$ and $C_{\star}\approx0.2467$.

\section{Conclusion}\label{Sec_Concl}
The covert capacity of the noncoherent Rayleigh-fading channel was analyzed by Tahmasbi, Savard, and Bloch \cite{Tahmasbi2020}, who showed that it is achieved with an amplitude-constrained input distribution that consists of a finite number of mass points including one a zero. However, their capacity expression contains an optimization over nonzero input symbols, which is difficult to solve in closed form.

In this paper, we obtained a closed-form expression of the covert capacity of noncoherent Rayleigh-fading channels that does not contain any optimization over input symbols. Our expression coincides with the lower bound by Tahmasbi, Savard, and Bloch \cite{Tahmasbi2020} that is achieved with OOK inputs, thereby resolving their conjecture that OOK achieves the covert capacity.

In covert communications, covertness is typically measured by comparing the warden's observation distribution $Q^n$, averaged over all messages and the secret key, against its distribution $Q_0^n$ when no symbols are transmitted. Possible distance measures considered in the literature include the total variation, the forward relative entropy $D(Q^n \| Q_0^n)$, and the reverse relative entropy $D(Q_0^n \| Q^n)$. While all three measures seem to be of comparable significance, often the forward relative entropy is considered, because it is more tractable. Here, we showed that, for the noncoherent Rayleigh-fading channel, the forward relative entropy is lower-bounded by the reverse relative entropy (Proposition~\ref{thm:arbitrary-ordering}). We then derived a converse under the reverse relative entropy constraint that matches the OOK achievability bound by Tahmasbi, Savard, and Bloch \cite{Tahmasbi2020}, derived under the forward relative entropy constraint (Theorem~\ref{Thm_Capacity}). Combined, these results demonstrate that both forward and reverse relative entropy covertness constraints give rise to the same covert capacity. To bound the reverse relative entropy, we applied the Donsker-Varadhan variational bound with a certain score function. Interestingly, this application of the Donsker-Varadhan bound worked well for the reverse relative entropy, but seems to give trivial results for the forward relative entropy.

By Pinsker's inequality, total variation is upper-bounded by the square-root of half the forward or reverse relative entropy. As a consequence, any rate that is $\delta$-achievable under either the forward or the reverse relative entropy constraint is also $\sqrt{\delta/2}$-achievable under the total variation constraint. However, to the best of our knowledge, an exact closed-form expression of the covert capacity under the total variation constraints remains open.

\ifdefined\appendices
\appendices
\else
\appendix
\fi

\section{Forward Relative Entropy for Infinite Transmit Energy}
\label{app:infinite_energy}
Let
\begin{equation}
E_n \triangleq \frac{1}{M_n}\sum_{m=1}^{M_n} \sum_{i=1}^n \E_{S_n}[a_i(m,S_n)].
\end{equation}
We derive a lower bound on $\DF$ by using the Donsker-Varadhan bound (Lemma~\ref{lem:variational}) with the bounded function
\begin{equation}
    G_{\Delta}(u^n) = \frac{1}{2}\min\left\{\sum_{i=1}^n u_i,\Delta\right\}
\end{equation}
for some arbitrary $\Delta>0$. Note that
\begin{IEEEeqnarray}{lCl}
    \E_{Q_0^n}\!\left[e^{G_{\Delta}(U^n)}\right] & \leq & \E_{Q_0^n}\!\left[e^{\frac{1}{2}\sum_{i=1}^n U_i}\right] \nonumber\\
    & = & \prod_{i=1}^n \E_{Q_0}\!\left[e^{\frac{1}{2}U_i}\right] \nonumber\\
    & = & 2^n
\end{IEEEeqnarray}
where the second and third steps follow because, under $Q_0^n$, $U_1,\ldots,U_n$ are i.i.d.\ $\operatorname{Exp}(1)$.
Evaluating the Donsker-Varadhan bound \eqref{eq:DV} at the function $G_{\Delta}(\cdot)$ thus yields
\begin{equation}
\DF = D(Q^n \| Q_0^n) \geq \frac{1}{2}\E_{Q^n}\!\left[\min\left\{\sum_{i=1}^n U_i, \Delta\right\}\right] - n\log 2. \label{eq:DF_LB_app}
\end{equation}
By the monotone convergence theorem, as we let $\Delta\to\infty$, the first term on the right-hand side of \eqref{eq:DF_LB_app} converges to
\begin{IEEEeqnarray}{lCl}
    \frac{1}{2}\E_{Q^n}\!\left[\sum_{i=1}^n U_i\right] & = & \frac{1}{2}\sum_{i=1}^n \E_{M,S_n}\left[1+a_i(M,S_n)\right] \nonumber\\
    & =& \frac{1}{2}\frac{1}{M_n}\sum_{m=1}^{M_n}\sum_{i=1}^n \left(1+\E_{S_n}[a_i(m,S_n)]\right) \nonumber\\
    & = & \frac{1}{2}(n+E_n)
\end{IEEEeqnarray}
where the first step follows from the law of total expectation for nonnegative random variables and from the fact that, under $Q^n$, the conditional expected value of $U_i$, given $(M,S_n)=(m,s)$, is $1+a_i(m,s)$. We thus obtain the lower bound
\begin{equation}
    \DF \geq \frac{1}{2}(n+E_n) - n\log 2
\end{equation}
from which we conclude that $E_n = \infty$ implies $\DF = \infty$, as claimed.

\section{Proof of Lemma~\ref{Lem_Average_Constraint}} \label{Appendix_Lem_AverageCons}
	Define the set of ``good" secret keys as
	\begin{equation}
		\mathcal{S}_n^{\text{g}}
		\triangleq	\left\{s\in\mathcal{S}_n:
		P_{\text{e}}^{(n)}(s)\leq \sqrt{\epsilon_n}	\right\}.
	\end{equation}
	Markov's inequality yields
	\begin{IEEEeqnarray}{lCl}
		p_n & \triangleq & \Pr\{S_n\notin\mathcal{S}_n^{\text{g}}\}\nonumber\\
		& \leq & \frac{1}{\sqrt{\epsilon_n}}
		\E_{S_n}\!\left[\frac{1}{M_n}\sum_{m=1}^{M_n} \mathsf{P}_{x^n(m,S_n)}	\bigl(\mathcal{D}_m^{\mathrm c}(S_n)\bigr)\right]\nonumber\\
		& \leq & \sqrt{\epsilon_n} \nonumber\\
        & < & 1.
		\IEEEeqnarraynumspace
	\end{IEEEeqnarray}
	Thus, $\mathcal{S}_n^{\text{g}}$ is nonempty. Consider now a new key $\tilde{S}_n$ with distribution $P_{S_n\mid S_n\in\mathcal{S}_n^{g}}$ taking value in $\tilde{\mathcal{S}}_n = \mathcal{S}_n^{\text{g}}$. Clearly, this key satisfies $P_{\text{e}}^{(n)}(s)\leq\sqrt{\epsilon_n}$, $s\in\tilde{S}_n$, while $M_n$ remains unchanged.
	
	If $p_n=0$, then $\widetilde{Q}^n=Q^n$, and \eqref{eq:expurgation-forward-kl} follows immediately. 
	Otherwise, let $B=\mathds{1}_{\{S_n\notin\mathcal{S}_n^{\mathrm g}\}}$, and denote Willie's conditional received-energy distributions, conditioned on $B=0$ and $B=1$, by $Q_{\mathrm g}^n$ and $Q_{\mathrm b}^n$, respectively. Then
	\begin{equation}
		Q^n=(1-p_n)Q_{\mathrm g}^n+p_nQ_{\mathrm b}^n
		\quad \text{and} \quad
		\tilde{Q}^n=Q_{\mathrm g}^n.
	\end{equation}
	Applying the chain rule for relative entropy gives
	\begin{IEEEeqnarray}{lCl}
		\IEEEeqnarraymulticol{3}{l}{(1-p_n)\D(Q_{\mathrm g}^n\|Q_0^{ n})
			+p_n\D(Q_{\mathrm b}^n\|Q_0^{ n}) }\nonumber\\
		\quad & = &	\D(P_{B,U_Z^n}\|P_B Q_0^{ n}) 	\nonumber\\
		& = &	\D(Q^n\|Q_0^{ n})+I(B;U_Z^n)	\nonumber\\
		& \leq & \delta+\Hb(p_n).
		\IEEEeqnarraynumspace
	\end{IEEEeqnarray}
	Lower-bounding $\D(Q_{\mathrm b}^n\|Q_0^{ n})$ by zero, dividing by $1-p_n$, and replacing $Q_{\mathrm g}^n$ by $\tilde{Q}^n$, yields
    \begin{equation}
        D(\tilde{Q}^n \| Q_0^n) \leq \frac{\delta + \Hb(p_n)}{1-p_n}.
    \end{equation}
    The claim \eqref{eq:expurgation-forward-kl} follows then by the monotonicity of the binary entropy function for $0 \leq p_n \leq 1/2$ and $1-p_n\geq1-\sqrt{\epsilon_n}$, since    $p_n\leq\sqrt{\epsilon_n}\leq1/2$ for all sufficiently large $n$.

\section{Proof of Lemma~\ref{Lem_llr-properties}} \label{Appendix_Lem_llr}
\subsubsection*{Proof of 1)} By \eqref{eq:likelihood-ratio}, for every message-key pair $(m,s)$,
\begin{equation}
	\prod_i(1+a_i(m,s))^{-1}
	\leq\frac{\mathsf{q}_{a^n(m,s)}(z^n)}{\mathsf{q}_0^{ n}(z^n)}
	\leq e^{\beta_{\max}\sum_i|z_i|^2}\leq e^{\sum_i|z_i|^2}.
	\label{eq:UL_Bound}
\end{equation}
Averaging over both messages and the key, then taking logarithms, proves \eqref{eq:llr-bounds}.

Since $0\leq a_i(m,s)<\infty$ for every pair $(m,s)$, we have that $\beta_{\max}$, which is the maximum of $a_i(m,s)/(1+a_i(m,s))$ over the finite sets $\{1,\ldots,n\}$, $\mathcal{M}_n$, and $\mathcal{S}_n$, satisfies $0\leq \beta_{\max}<1$. Similarly, we have $-\infty<c_n\leq 0$, because $(1+a_i(m,S_n))^{-1} \in (0,1]$ almost surely, and because the expected value of a strictly positive random is positive, too.
	\subsubsection*{Proof of 2)} Since $c_n\le0$,
	\begin{equation}
		|\ell_n(z^n)|\leq-c_n+\beta_{\max}\sum_{i=1}^n|z_i|^2. \label{eq:llr-absolute-bound}
	\end{equation}
	Under no transmission, $\E_0[|Z_i|^2]=1$, so $\E_0[|\ell_n(Z^n)|]\leq-c_n+n<\infty$.
	\subsubsection*{Proof of 3)}  Under transmission, averaging over both the uniform message and the secret key gives
	\begin{equation}
		\E_{\mathsf{Q}^{n}}\!\left[	\sum_{i=1}^n|Z_i|^2	\right]
		=\E_{S_n}\!\left[\frac{1}{M_n}\sum_{m=1}^{M_n}	\sum_{i=1}^n(1+a_i(m,S_n))\right]
		<\infty
	\end{equation}
	where finiteness follows because $n$ and $\sum_{m=1}^{M_n}\sum_{i}^n \E_{S_n}[a_i(m,S_n)]\sum_{m=1}^{M_n}\sum_{i}^n \E_{S_n}[a_i(m,S_n)]/M_n$ are finite by assumption. Thus, by \eqref{eq:llr-absolute-bound}, we obtain
	\begin{equation}
		\E_{\mathsf{Q}^{n}}[|\ell_n(Z^n)|]
		\leq -c_n+\beta_{\max}\left(n+\E_{S_n}\!\left[\frac{1}{M_n}\sum_{m=1}^{M_n}	\sum_{i=1}^n a_i(m,S_n)\right]\right)
		<\infty.
	\end{equation}
	\subsubsection*{Proof of 4)}  Under no-transmission, the variables $U_i=|Z_i|^2, i=1,\ldots,n$, i.i.d.\ $\operatorname{Exp}(1)$. Therefore, with $t<1$,
	\begin{equation}
		\E_0[e^{tU_i}]
		=\int_0^\infty e^{-(1-t)u}\dd u
		=\frac{1}{1-t}.	\label{eq:exponential-mgf}
	\end{equation}
	Then, by \eqref{eq:exponential-mgf}, for $0<\theta<1/\beta_{\max}$, we have
	\begin{IEEEeqnarray}{lCl}
		\E_0[e^{\theta\ell_n(Z^n)}] & \leq & \E_0\left[e^{\theta\beta_{\max}\sum_{i=1}^n U_i}\right]\nonumber\\
		 & = & \prod_{i=1}^n	\E_0[e^{\theta\beta_{\max}U_i}]\nonumber\\
		 & = & (1-\theta\beta_{\max})^{-n}\nonumber\\
		 & < & \infty
			\IEEEeqnarraynumspace \label{eq:llr-positive-moment}
	\end{IEEEeqnarray}
	where the third step follows by evaluating the expected value over $U_i$.
    
	For $\theta<0$, the lower bound $\ell_n(Z^n)\geq  c_n$ implies  $\E_0[e^{\theta\ell_n(Z^n)}]\leq e^{\theta c_n}$. Noting that $c_n>-\infty$, we obtain $\E_0[e^{\theta\ell_n(Z^n)}]<\infty$. At $\theta=0$, $\E_0[e^{\theta\ell_n(Z^n)}]=1<\infty$.
	
	Since $\beta_{\max}<1$, we can choose a sufficiently small $\varepsilon>0$ such that $(1+\varepsilon)\beta_{\max}<1$. For every $\theta\in(0,1+\varepsilon)$, we thus have
	\begin{equation}
		0\leq\theta\beta_{\max}	\leq (1+\varepsilon)\beta_{\max}<1
	\end{equation}
	so \eqref{eq:llr-positive-moment} holds. Combining this with the estimates for $\theta<0$ and $\theta=0$, we conclude that
	$\E_0[e^{\theta\ell_n(Z^n)}]<\infty$ for $\theta\in(-\varepsilon,1+\varepsilon)$.

\section{Proof of Lemma~\ref{lem:K-regularity}} \label{Appendix_Lem_K-regularity}
	\subsubsection*{Proof of 1)}
	Since $\ell_n(z^n)$ is independent of $\theta$, the $k$-th derivative of $e^{\theta\ell_n(z^n)}$ is 
	\begin{equation}
		\frac{\partial^k}{\partial \theta^k}e^{\theta\ell_n(z^n)}
		=\ell_n(z^n)^k e^{\theta\ell_n(z^n)}.
	\end{equation}
	The pointwise bounds and $\beta_{\max}<1$ used here follow from Lemma~\ref{Lem_llr-properties}-1). Choose $\varepsilon>0$ such that $(1+\varepsilon)\beta_{\max}<1$. Denoting $u_i = |z_i|^2$, it then follows from \eqref{eq:llr-bounds} that
	\begin{equation}
		|\ell_n(z^n)|\leq |c_n|+\beta_{\max}\sum_i u_i.
	\end{equation}
	Furthermore, for $\theta\in[-\varepsilon,1+\varepsilon]$, we have
	\begin{equation}
		\theta\ell_n(z^n)
		\leq \varepsilon|c_n|+(1+\varepsilon)\beta_{\max}\sum_{i=1}^n u_i.
	\end{equation} 
	For every positive integer $k$, using $(a+b)^k\leq C(a^k+b^k)$ for $a,b\geq 0$ and some constant $0<C<\infty$ independent of $\theta$, we obtain
	\begin{IEEEeqnarray}{lCl}
		|\ell_n(z^n)|^k e^{\theta\ell_n(Z^n)} & \leq & \left(|c_n|+\beta_{\max}\sum_{i=1}^n u_i\right)^k		
				\exp\!\left(\varepsilon|c_n|+(1+\varepsilon)\beta_{\max}\sum_i u_i\right)  
				\nonumber\\
		 & \leq & C \left(|c_n|^k+\beta^k_{\max} \left(\sum_{i=1}^n u_i \right)^k \right) \exp\!\left(\varepsilon|c_n|+(1+\varepsilon)\beta_{\max}\sum_i u_i\right) 
				\IEEEeqnarraynumspace \label{eq:derivative-domination}
	\end{IEEEeqnarray}
	The RHS of \eqref{eq:derivative-domination} is independent of $\theta\in[-\varepsilon,1+\varepsilon]$. Under no-transmission, $U_1,\ldots,U_n$ are i.i.d.\ $\operatorname{Exp}(1)$. Since $(1+\varepsilon)\beta_{\max}<1$, it follows that $\E_0\left[ |\ell_n(Z^n)|^k e^{\theta\ell_n(Z^n)}\right] <\infty$ upon evaluating the expected value over $U_i$; cf.~\eqref{eq:llr-positive-moment}.
    
	We next prove the derivative formula using induction. By Part~3) of Lemma~\ref{Lem_llr-properties} (c.f. \eqref{eq:llr-positive-moment}) and the positivity of the integrand,
	\begin{equation}
		0<\psi_n(\theta)
		=\E_0[e^{\theta\ell_n(Z^n)}]<\infty,
		\qquad \theta\in(-\varepsilon,1+\varepsilon).
		\label{eq:Z-neighborhood}
	\end{equation}
	For $k=0$, the formula holds by the definition $\psi_n^{(0)}(\cdot)=\psi_n(\cdot)$. For $k\geq 0$, suppose that $\psi_n^{(k)}(\cdot)$ exists and satisfies $\psi_n^{(k)}(\theta)=\E_0[\ell_n^k(Z^n) e^{\theta\ell_n(Z^n)}]$. By \eqref{eq:derivative-domination}, $\E_0[|\ell_n(Z^n)|^k e^{\theta\ell_n(Z^n)}]<\infty$ for $\theta\in(-\varepsilon,1+\varepsilon)$. 
	Next, we consider the $(k+1)$-th derivative $\psi_n^{(k+1)}(\cdot)$. Since, $\ell(z^n)$ does not depend on $\theta$, the $(k+1)$-th derivative of $\theta \mapsto \ell_n(z^n)e^{\theta \ell_n(z^n)}$ is given by $\ell_n(z^n)^{k+1}e^{\theta \ell_n(z^n)}$. By replacing $k$ with $k+1$ in \eqref{eq:derivative-domination}, we obtain
		\begin{equation}
			\left|	\frac{\partial}{\partial\theta}	\left(\ell_n^k(z^n) e^{\theta\ell_n(z^n)}\right)	\right|
			\leq  C \left(|c_n|^{k+1}+\beta^{k+1}_{\max} \left(\sum_{i=1}^n u_i \right)^{k+1} \right) \exp\!\left(\varepsilon|c_n|+(1+\varepsilon)\beta_{\max}\sum_i u_i\right) 
		\end{equation}
		which is independent of $\theta$, and whose expected value is finite since $(1+\varepsilon)\beta_{\max} < 1$. Therefore, the Leibniz integral rule \cite[Thm.~2.27(b)]{Folland1999} applies and we can swap derivative and expectation:
	\begin{IEEEeqnarray}{lCl}
		\psi_n^{(k+1)}(\theta) & = & \frac{\partial}{\partial \theta}	\E_0[\ell_n^k(Z^n) e^{\theta\ell_n(Z^n)}]  \nonumber\\
		 & = & \E_0\!\left[\frac{\partial}{\partial\theta}
					\left(\ell_n^k(Z^n) e^{\theta\ell_n(Z^n)}\right)\right]\nonumber\\
		 & = & \E_0[\ell_n^{k+1}(Z^n) e^{\theta\ell_n(Z^n)}] \nonumber\\
		 & < & \infty.\IEEEeqnarraynumspace
	\end{IEEEeqnarray}
	Thus, by induction, derivatives of every order exist. This also implies that, for every nonnegative integer $k$, $\theta\mapsto \psi_n^{(k)}(\theta)$ is differentiable and hence continuous. To summarize, for every nonnegative integer $k$, $\psi_n^{(k)}(\cdot)$ satisfies
	\begin{equation}
		\psi_n^{(k)}(\theta)
		=\E_0[\ell_n^k(Z^n) e^{\theta\ell_n(Z^n)}] 
		\quad \text{and} \quad
		|\psi_n^{(k)}(\theta)|
		\leq \E_0[|\ell_n(Z^n)|^k e^{\theta\ell_n(Z^n)}]<\infty.
	\end{equation}
    
	\subsubsection*{Proof of 2)}
	By Part~1), $\psi_n(\cdot)$ has finite and continuous derivatives of every order on  $(-\varepsilon,1+\varepsilon)$.	Moreover, by \eqref{eq:Z-neighborhood}, $K_n(\theta)=\log \psi_n(\theta)$ is well-defined. It follows that
	\begin{IEEEeqnarray}{rCl}
		K_n'(\theta) & = & \frac{\psi_n'(\theta)}{\psi_n(\theta)},\IEEEeqnarraynumspace\\
		K_n''(\theta) & = & \frac{\psi_n''(\theta)}{\psi_n(\theta)}
			-\frac{[\psi_n'(\theta)]^2}{[\psi_n(\theta)]^2},\IEEEeqnarraynumspace\\
		K_n'''(\theta) & = & \frac{\psi_n'''(\theta)}{\psi_n(\theta)}
			-\frac{3\psi_n'(\theta)\psi_n''(\theta)}{[\psi_n(\theta)]^2}
			+\frac{2[\psi_n'(\theta)]^3}{[\psi_n(\theta)]^3}.\IEEEeqnarraynumspace
	\end{IEEEeqnarray}
	Since $\psi_n(\cdot)>0$ and $\psi_n(\cdot)$ has finite and continuous derivatives of every order, $K_n(\cdot)$ has finite and continuous derivatives	of every order on $(-\varepsilon,1+\varepsilon)$. It follows from the extreme value theorem that 
	\begin{equation}
		\sup_{\theta\in[0,1]}|K_n^{(j)}(\theta)|=\max_{\theta\in[0,1]}|K_n^{(j)}(\theta)|<\infty, \quad j=0,1,2,3,
	\end{equation}
	where $K_n^{(0)}(\cdot)=K_n(\cdot)$. In particular, the endpoint derivatives $K'(0)$ and $K'(1)$ exist and are finite.

%

\section{Proof of Lemma~\ref{lem:score}}\label{Appendix_Lem_Score}
\subsubsection*{Proof of 1)}
For $0\leq a<1/\hat{a}$,
\begin{IEEEeqnarray}{lCl}
	\E_{Q_{a}}[L_{\hat{a}}(U)]
     & = & \frac{1}{(1+a)(1+\hat{a})}	\int_0^\infty	\exp\left[-\frac{1-\hat{a} a}{(1+a)(1+\hat{a})}u\right]\dd u \nonumber\\
	 & = & \frac{1}{(1+a)(1+\hat{a})}	\frac{(1+a)(1+\hat{a})}{1-\hat{a} a}\nonumber\\
	 & = & \frac{1}{1-\hat{a} a}.\IEEEeqnarraynumspace
\end{IEEEeqnarray}
Thus,
	\begin{equation}
		k_{\hat{a}}(a) = \E_{Q_a}[L_{\hat{a}}(U)-1]
		=\frac{\hat{a} a}{1-\hat{a} a}
		\geq \hat{a} a, \quad 0 \leq a \leq \frac{1}{\hat{a}}.
	\end{equation}
	
\subsubsection*{Proof of 2)}
Under no-transmission, we have
\begin{equation}
	\E_{Q_0}[L_{\hat{a}}]
	=\int_0^\infty q_0(u)\frac{q_{\hat{a}}(u)}{q_0(u)}\dd u=1.
\end{equation}
Thus $\E_{Q_0}[\psi_{\hat{a}}]=0$.
Moreover,
\begin{IEEEeqnarray}{lCl}
	\E_{Q_0}\big[L_{\hat{a}}^2\big]
 & = & \frac{1}{(1+\hat{a})^2}	\int_0^\infty \exp\left[-\frac{1-\hat{a}}{1+\hat{a}}u\right]\dd u\nonumber\\
 & = & \frac{1}{1-\hat{a}^2}.\IEEEeqnarraynumspace
\end{IEEEeqnarray}	
Consequently, for $0<\hat{a}<1$,
\begin{equation}
	v_{\hat{a}}
	=\E_{Q_0}\big[(L_{\hat{a}}-1)^2\big]
	=\E_{Q_0}\big[L_{\hat{a}}^2\big]-2\E_{Q_0}\big[L_{\hat{a}}\big]+1
	=\frac{\hat{a}^2}{1-\hat{a}^2}
	<\infty.
\end{equation}
    
\subsubsection*{Proof of 3)}
Let $U_0\sim Q_0$, and define $U_a=(1+a)U_0$. Then $U_a\sim Q_a$ and $U_a\geq U_0$ almost surely for every $a\geq 0$. Since
\begin{equation}
	\psi_{\hat{a}}'(u)
	=\frac{\hat{a}}{(1+\hat{a})^2} e^{\hat{a} u/(1+\hat{a})}>0
\end{equation}
the function $u\mapsto \psi_{\hat{a}}(u)$ is strictly increasing. Consequently, for every $t\geq 0$, $e^{-t\psi_{\hat{a}}(U_a)}\leq e^{-t\psi_{\hat{a}}(U_0)}$ almost surely. Moreover,
\begin{equation}
	\psi_{\hat{a}}(u)
	\geq \psi_{\hat{a}}(0)
	=-\frac{\hat{a}}{1+\hat{a}}, \qquad u\geq 0. \label{eq:score-lower}
\end{equation}
Taking expectations, and using \eqref{eq:score-lower}, yields
\begin{equation}
	0<
	\E_{Q_a}\!\left[e^{-t\psi_{\hat{a}}(U)}\right]
	\leq
	\E_{Q_0}\!\left[e^{-t\psi_{\hat{a}}(U)}\right]
	\leq
	e^{t\hat{a}/(1+\hat{a})}
	<\infty.
\end{equation}

\section{Proof of Lemma~\ref{lem:dual}} \label{Appendix_Lem_Dual}
Recall that
\begin{equation}
	k_{\hat{a}}(a)
	= \E_{Q_a}[L_{\hat{a}}(U)-1]
	= \frac{\hat{a}a}{1-\hat{a}a}, \quad 0 < a < \frac{1}{\hat{a}}.
\end{equation}
Define
\begin{equation}
	R(\hat{a},a) \triangleq \begin{cases} \frac{f(a)}{k_{\hat{a}}(a)}, \quad &
	0<a<1/\hat{a}\\0, \quad & a=0. \end{cases}
\end{equation}
$f(a)=\int_0^a u/(1+u)\,\dd u\leq\int_0^a u\,\dd u=a^2/2$, we have
\begin{equation}
	0\leq R(\hat{a},a)
	=\frac{f(a)(1-\hat{a}a)}{\hat{a}a}
	\leq \frac{a}{2\hat{a}}
\end{equation}
which vanishes as $a\to 0$. Consequently, $a\mapsto R(\hat{a},a)$ is continuous on $[0,1]$ and therefore attains its maximum on this interval. Furthermore, since $R(\hat{a},a)>0$ for $0<a \leq 1$, this maximum is strictly positive. In particular, $\lambda(\hat{a})\triangleq \sup_{a\in[0,1]} R(\hat{a},a)$ satisfies
\begin{equation}
	0< \lambda(\hat{a})
	\leq \frac{1}{2\hat{a}}
	< \infty.
\end{equation}
Note that $\lambda(\hat{a})$ is independent of $\bar{a}$.

We next establish the upper bound \eqref{eq:capped-majorant} for different ranges of $a$.

\subsubsection{$a\in[0,1]$}
Fix an arbitrary $L\in(1,1/\hat{a})$. For $0<a\leq 1$, the definition of $\lambda(\hat{a})$ gives $f(a)\leq\lambda(\hat{a})k_{\hat{a}}(a)$. Since $L>1$, we have $\min\{a,L\}=a$ throughout this range. At $a=0$, the same comparison holds because $f(0)=k_{\hat{a}}(0)=0$. Consequently,
	\begin{equation}
		f(a)\leq \lambda(\hat{a}) k_{\hat{a}}(\min\{a,L\}),
		\qquad 0\leq a\leq1. \label{eq:P1}
	\end{equation}

\subsubsection{$a\in(1,\min\{\bar{a},L\}]$} 
Again, fix an arbitrary $L\in(1,1/\hat{a})$. The derivative of $a\mapsto R(\hat{a},a)$ is given by
	\begin{equation}
		\frac{\partial R(\hat{a},a)}{\partial a}
		=\frac{a}{\hat{a}(1+a)}\bigl(T(a)-\hat{a}\bigr) \label{eq:R'}
	\end{equation}
	where $T(\cdot)$ was defined in \eqref{eq:ratio-derivative-aux}. Recall that $a\mapsto T(a)$ is strictly decreasing on $(0,\infty)$, and $T(1)=2\log2-1\triangleq \hat{a}_{\mathrm c}$.
	Together with the assumption $\hat{a}\geq\hat{a}_{\mathrm c}$, this yields that
	\begin{equation}\label{eq:T(a)<T(1)}
		T(a)<T(1)= \hat{a}_{\mathrm c}\leq \hat{a},	\qquad 1<a<1/\hat{a}.
	\end{equation}
	Combining \eqref{eq:T(a)<T(1)} with \eqref{eq:R'} thus implies that $a \mapsto R(\hat{a},a)$ is strictly decreasing for $1<a<1/\hat{a}$. Since $\min\{\bar a,L\}\leq L<1/\hat a$, this
	monotonicity applies throughout $(1,\min\{\bar a,L\}]$. Consequently, for $1<a\leq\min\{\bar{a},L\}\leq L<1/\hat a$, we have that
	\begin{equation}
		R(\hat{a},a)
		\leq R(\hat{a},1)
		\leq \lambda(\hat{a})
	\end{equation}
    where the second inequality follows because $\lambda(\hat{a}) = \sup_{a\in[0,1]}R(\hat{a},a)$. Since $a\leq L$ in the range $a\in(1,\min\{\bar{a},L\}]$,  we have $\min\{a,L\}=a$. Therefore,
	\begin{equation}
		f(a)\leq\lambda(\hat{a}) k_{\hat{a}}(\min\{a,L\}),
		\quad 1<a\leq\min\{\bar{a},L\}. \label{eq:P2}
	\end{equation}

    \subsubsection{$a\in(L,\bar{a}]$}
Since $\lambda(\hat{a})>0$, $f(\bar{a})<\infty$, and
	\begin{equation}
	k_{\hat{a}}(L)
	=\frac{\hat{a}L}{1-\hat{a}L} \to \infty, \quad\text{as $L \nearrow 1/\hat{a}$}
	\end{equation}
	we can choose a fixed $L\in(1,1/\hat{a})$, depending only on $(\bar{a},\hat{a})$, such that $\lambda(\hat{a})k_{\hat{a}}(L)\geq f(\bar{a})$. Since $f(\cdot)$ is increasing, this gives
	\begin{equation}
		f(a)\leq f(\bar{a})
		\leq \lambda(\hat{a})k_{\hat{a}}(L)
		=\lambda(\hat{a})k_{\hat{a}}(\min\{a,L\}),	\qquad L<a\leq \bar{a}. \label{eq:P3}
	\end{equation}

Combining \eqref{eq:P1}, \eqref{eq:P2}, and
\eqref{eq:P3}, we obtain
\begin{equation}
	f(a)\leq \lambda(\hat{a}) k_{\hat{a}}(\min\{a,L\}),
	\qquad 0\leq a\leq \bar{a} \label{eq:fa_1}
\end{equation}
which is \eqref{eq:capped-majorant}.

\section{Proof of Lemma~\ref{lem:mgf}} \label{Appendix_Lem_MGF}

By \eqref{eq:r} and the definition of $\beta_{\hat{a}}$ in \eqref{eq:beta_ahat_def}, we have $r\beta_{\hat{a}}(1+L)<1$. We first derive an upper bound that is valid for all $a\in[0,L]$ and $0<t\leq 1$. Let $U_a=(1+a)U_0\sim Q_a$ with $U_0\sim\operatorname{Exp}(1)$. Since $U_a\sim Q_a$, we have that
\begin{equation}
	M_a(t)=\E\!\left[e^{-t\psi_{\hat{a}}((1+a)U_0)}\right]. \label{eq:coupled-mgf}
\end{equation}
For future reference, integration by parts gives
\begin{equation}
	\E[U_0e^{cU_0}]
	=\int_0^\infty u e^{-(1-c)u}\dd u
	=\frac{1}{(1-c)^2},\qquad c<1. \label{eq:exp-first-moment-identity}
\end{equation}
Since $u\geq 0$ and $\beta_{\hat{a}}>0$, we have $e^{\beta_{\hat{a}}u}\geq 1$ and, hence,
\begin{equation}
	\psi_{\hat{a}}(u)
	=\frac{e^{\beta_{\hat{a}}u}}{1+\hat{a}}-1
	\geq \frac{1}{1+\hat{a}}-1
	=-\beta_{\hat{a}}.
\end{equation}
Thus, for $0<t\leq 1$, $e^{-t\psi_{\hat{a}}(u)}\leq e^{\beta_{\hat{a}}}$ and $\psi'_{\hat{a}}(u)=\frac{\hat{a}}{(1+\hat{a})^2}e^{\beta_{\hat{a}}u}>0$. It follows that, for $0<t\leq 1$ and $a\in[0,L]$,
\begin{IEEEeqnarray}{lCl}
	\left|\frac{\partial}{\partial a} e^{-t\psi_{\hat{a}}((1+a)U_0)}\right|
	 & = & t U_0\psi'_{\hat{a}}((1+a)U_0) e^{-t\psi_{\hat{a}}((1+a)U_0)}\nonumber\\
	 & \leq & \frac{\hat{a} e^{\beta_{\hat{a}}}}{(1+\hat{a})^2} U_0 e^{\beta_{\hat{a}}(1+L)U_0}.
		\IEEEeqnarraynumspace \label{eq:mgf-derivative-envelope}
\end{IEEEeqnarray}
We next note that, for $z\in\mathbb{R}$, $t>0$, and $1<r<2$,
\begin{equation}
	1-e^{-tz}
	\leq 1-e^{-tz_+}
	\leq \min\{tz_+,1\}
	\leq (tz_+)^{r-1},
	\label{eq:negative-factor-bound}
\end{equation}
where $z_+= \max\{z,0\}$. The last inequality in \eqref{eq:negative-factor-bound} uses $\min\{u,1\}\leq u^{r-1}$ for $u\geq 0$. We thus obtain that
\begin{IEEEeqnarray}{lCl}
\frac{\partial M_a(t)}{\partial a} & = & -t\E\!\left[U_0\psi'_{\hat{a}}((1+a)U_0)
		e^{-t\psi_{\hat{a}}((1+a)U_0)}\right]\nonumber\\
& = & -t\E[U_0\psi'_{\hat{a}}((1+a)U_0)]
	 	+t\E\!\left[U_0\psi'_{\hat{a}}((1+a)U_0)	\bigl(1-e^{-t\psi_{\hat{a}}((1+a)U_0)}\bigr)\right]	\nonumber\\
& \leq & -t\E[U_0\psi'_{\hat{a}}((1+a)U_0)]
	 	+t^r\E\!\left[U_0\psi'_{\hat{a}}((1+a)U_0)	\bigl(\psi_{\hat{a}}((1+a)U_0)_+\bigr)^{r-1}\right]
	\IEEEeqnarraynumspace \label{eq:mgf-derivative-split}
\end{IEEEeqnarray}
where the first equality follows by the interchange of differentiation and expectation, which is justified by the Leibnitz integration rule, since the right-hand side of~\eqref{eq:mgf-derivative-envelope} is integrable	by~\eqref{eq:exp-first-moment-identity} and $\beta_{\hat{a}}(1+L)<1$.
        
By \eqref{eq:exp-first-moment-identity},
\begin{IEEEeqnarray}{lCl}
	\E[U_0\psi'_{\hat{a}}((1+a)U_0)] & = & \frac{\hat{a}}{(1+\hat{a})^2} \E[U_0e^{\beta_{\hat{a}}(1+a)U_0}]\nonumber\\
	& = & \frac{\hat{a}}{(1+\hat{a})^2 \big(1-\beta_{\hat{a}}(1+a)\big)^2}\nonumber\\
	& = & \frac{\hat{a}}{(1-\hat{a} a)^2} \nonumber\\
	 & = & k'_{\hat{a}}(a).	\IEEEeqnarraynumspace \label{eq:score-mean-derivative-calculation}
\end{IEEEeqnarray}
Moreover, since $0\leq \psi_{\hat{a}}(u)_+\leq e^{\beta_{\hat{a}}u}/(1+\hat{a})$, we have
\begin{equation}
	\psi'_{\hat{a}}(u)(\psi_{\hat{a}}(u)_+)^{r-1}
	\leq \frac{\hat{a}}{(1+\hat{a})^{r+1}}e^{r\beta_{\hat{a}}u},
	\qquad u\geq 0. \label{eq:psi_inq}
\end{equation}
Together with \eqref{eq:exp-first-moment-identity}, this yields
\begin{IEEEeqnarray}{lCl}
	\IEEEeqnarraymulticol{3}{l}{\E\!\left[U_0\psi'_{\hat{a}}((1+a)U_0)
		\bigl(\psi_{\hat{a}}((1+a)U_0)_+\bigr)^{r-1}\right]} \nonumber\\
	\quad & \leq & \frac{\hat{a}}{(1+\hat{a})^{r+1}}
			\E[U_0e^{r\beta_{\hat{a}}(1+a)U_0}]\nonumber\\
	\quad & = & \frac{\hat{a}}{(1+\hat{a})^{r+1} \big(1-r\beta_{\hat{a}}(1+a)\big)^2}\nonumber\\
	\quad & \leq & \frac{\hat{a}}{(1+\hat{a})^{r+1} \left(1-r\beta_{\hat{a}}(1+L)\right) ^2} \nonumber\\
	& \triangleq & H(\hat{a},L,r)
	\IEEEeqnarraynumspace \label{eq:uniform-energy-remainder}
\end{IEEEeqnarray}
which is finite. Applying \eqref{eq:score-mean-derivative-calculation} and \eqref{eq:uniform-energy-remainder} to \eqref{eq:mgf-derivative-split} gives
\begin{equation}
	\frac{\partial M_a(t)}{\partial a}
	\leq -tk'_{\hat{a}}(a)+H(\hat{a},L,r)t^r,
	\quad a\in[0,L],\quad0<t\leq 1.
	\label{eq:mgf-derivative-bound_F}
\end{equation}
By integrating both sides of the inequality over $[0,a]$, and by using that $k_{\hat{a}}(0)=0$, we obtain
\begin{IEEEeqnarray}{lCl}
	M_a(t) & = & \int_0^a\frac{\partial M_s(t)}{\partial s}\dd s + M_0(t)
		\nonumber\\
	& \leq & M_0(t)-tk_{\hat{a}}(a)+H(\hat{a},L,r)at^r.
	\IEEEeqnarraynumspace \label{eq:mgf-integrated-derivative}
\end{IEEEeqnarray}
Since $k_{\hat{a}}(a)\geq \hat{a} a$ on $[0,L]$, this can be further bounded as
\begin{IEEEeqnarray}{lCl}
	M_a(t) & \leq & M_0(t)-tk_{\hat{a}}(a)+\frac{H(\hat{a},L,r)}{\hat{a}}k_{\hat{a}}(a)t^r \nonumber\\
	& = & M_0(t)-[t-C_2(\hat{a},L,r)t^r]k_{\hat{a}}(a)
	\IEEEeqnarraynumspace \label{eq:M-linear}
\end{IEEEeqnarray}
where $C_2(\hat{a},L,r)\triangleq H(\hat{a},L,r)/\hat{a}$.
    
We next use \eqref{eq:M-linear} to derive an upper bound on $\log M_a(t)$. Indeed,	Taylor's formula with integral remainder gives, for $0<t\leq 1$,
\begin{IEEEeqnarray}{lCl}
	\IEEEeqnarraymulticol{3}{l}{e^{-t\psi_{\hat{a}}(U_0)}-1+t\psi_{\hat{a}}(U_0)} \nonumber\\
	\quad & = & t^2\psi_{\hat{a}}(U_0)^2
		\int_0^1(1-s)e^{-st\psi_{\hat{a}}(U_0)}\dd s		\IEEEeqnarraynumspace \nonumber\\
	& \leq & t^2\left(\psi_{\hat{a}}(U_0)\right)^2\int_0^1(1-s)e^{\beta_{\hat{a}}}\,\mathrm{d}s	\nonumber\\
	& = & \frac{t^2e^{\beta_{\hat{a}}} \left(\psi_{\hat{a}}(U_0)\right)^2}{2} \IEEEeqnarraynumspace \label{eq:null-remainder-envelope}
\end{IEEEeqnarray}
where the inequality follows because $e^{-st\psi_{\hat{a}}(U_0)}\leq e^{\beta_{\hat{a}}}$ for $0\leq s\leq 1$. Together with $\E[\psi_{\hat{a}}(U_0)]=0$ and $\E[\left(\psi_{\hat{a}}(U_0)\right)^2]=v_{\hat{a}}$, this yields
\begin{IEEEeqnarray}{lCl}
	M_0(t)-1 & = & \E_{Q_0}[e^{-t\psi_{\hat{a}}(U_0)}-1+t\psi_{\hat{a}}(U_0)]\nonumber\\
	 & \leq & \frac{e^{\beta_{\hat{a}}}}{2}t^2
	\E_{Q_0}[\left(\psi_{\hat{a}}(U_0)\right)^2]\nonumber\\
	 & = & \frac{e^{\beta_{\hat{a}}}v_{\hat{a}}}{2}t^2. \IEEEeqnarraynumspace \label{eq:M0-reciprocal-bound}
\end{IEEEeqnarray}
Let
\begin{IEEEeqnarray}{rCl}
	K(\hat{a}) & \triangleq  & \frac{e^{\beta_{\hat{a}}}v_{\hat{a}}}{2},\nonumber\\
	C(\hat{a},L,r) & \triangleq  & C_2(\hat{a},L,r)+K(\hat{a}),\nonumber\\
	t_0(\hat{a},L,r) & \triangleq  & \min\left\{1, \left(2C(\hat{a},L,r) \right)^{-1/(r-1)}\right\}.\IEEEeqnarraynumspace
\end{IEEEeqnarray}
For $0<t\leq t_0(\hat{a},L,r)$, these choices ensure that
\begin{equation}
	t-C_2(\hat{a},L,r)t^r> t-C(\hat{a},L,r)t^r
	\geq t(1-C(\hat{a},L,r)t_0(\hat{a},L,r)^{r-1})
	\geq \frac{t}{2} >0. \label{eq:tC2}
\end{equation}
Using \eqref{eq:M0_LB}, \eqref{eq:M0-reciprocal-bound}, and $(1+x)^{-1}\geq 1-x$, $x\geq 0$, we have that
\begin{equation}
	1-K(\hat{a})t^2\leq \frac{1}{M_0(t)}\leq 1. \label{eq:1/M0}
\end{equation}
Consequently, \eqref{eq:tC2} and \eqref{eq:1/M0} yield
\begin{IEEEeqnarray}{lCl}
	\frac{t-C_2(\hat{a},L,r)t^r}{M_0(t)} & \geq & t(1-K(\hat{a})t^2)-C_2(\hat{a},L,r)t^r	\nonumber\\
	 & = & t-K(\hat{a})t^3-C_2(\hat{a},L,r)t^r\nonumber\\
	 & \geq & t-C(\hat{a},L,r)t^r \IEEEeqnarraynumspace \label{eq:mgf-final-coefficient}
\end{IEEEeqnarray}
where the last inequality uses $t^3\leq t^r$ for $0<t\leq 1$. Since $M_a(t)>0$, applying $\log x\leq x-1$ for $x>0$, and then \eqref{eq:M-linear}, gives
\begin{IEEEeqnarray}{lCl}
	\log M_a(t)-\log M_0(t) & \leq & \frac{M_a(t)}{M_0(t)}-1\nonumber\\
	 & \leq & -\frac{t-C_2(\hat{a},L,r)t^r}{M_0(t)} k_{\hat{a}}(a) \nonumber\\
	 & \leq & -(t-C(\hat{a},L,r)t^r)k_{\hat{a}}(a)
		\IEEEeqnarraynumspace \label{eq:uniform-mgf-final}
\end{IEEEeqnarray}
where the last step uses \eqref{eq:mgf-final-coefficient} and $k_{\hat{a}}(a)\geq 0$.
This proves \eqref{eq:uniform-mgf}. In particular, all constants and $t_0(\hat{a},L,r)$ depend only on $(\hat{a},L,r)$, and the estimates hold uniformly for $a\in[0,L]$.

It remains to prove \eqref{eq:null-expansion}. A Taylor series approximation of the exponential function yields, for every $u\geq 0$,
\begin{equation}
	\lim_{t\downarrow 0}\frac{e^{-t\psi_{\hat{a}}(u)}-1+t\psi_{\hat{a}}(u)}{t^2}
	=\frac{\left(\psi_{\hat{a}}(u)\right)^2}{2}. 
\end{equation}
Using $\E[\psi_{\hat{a}}(U_0)]=0$ and $\E[\psi_{\hat{a}}(U_0)^2]=v_{\hat{a}}<\infty$, the dominated convergence theorem yields then
\begin{IEEEeqnarray}{rCl}
	M_0(t) & = & \E_{Q_0}\!\left[e^{-t\psi_{\hat{a}}(U_0)}+t\psi_{\hat{a}}(U_0)\right] \nonumber\\
    & = & 1+\frac{v_{\hat{a}}}{2}t^2+o(t^2).
\end{IEEEeqnarray}
Using that $\log(1+x)=x+o(x)$ as $x\to0$ yields
\begin{equation}
    \log M_0(t) = \frac{v_{\hat{a}}}{2}t^2+o(t^2) \label{eq:null-mgf-detailed}
\end{equation}
thus proving \eqref{eq:null-expansion}.

\section*{Acknowledgment}
Fruitful discussions with Ligong Wang are gratefully acknowledged.

The authors used ChatGPT (OpenAI) as an auxiliary tool for exploring mathematical arguments, checking and refining proofs, and improving the exposition of the manuscript. All mathematical arguments were independently verified by the authors.

\bibliographystyle{IEEEtran}
\bibliography{Covert_Com}
 
\end{document}